\documentclass[aps,twocolumn,superscriptaddress,preprintnumbers,floats,floatfix]{revtex4}
\usepackage[colorlinks, citecolor=blue,anchorcolor=red,menucolor=red, linkcolor=red,filecolor=red,urlcolor=blue,frenchlinks=red,hypertexnames=false]{hyperref}

\usepackage{amsfonts}
\usepackage{amsmath}
\usepackage{amssymb}
\usepackage{CJKutf8}
\usepackage{color}
\usepackage{comment}
\usepackage{epsfig}
\usepackage{epstopdf}
\usepackage{float}
\usepackage{graphicx}
\usepackage{booktabs}
\usepackage{indentfirst}
\usepackage{longtable,lscape}
\usepackage{mathrsfs}
\usepackage{mathtools}
\usepackage{morefloats}
\usepackage{pifont}
\usepackage{txfonts}
\usepackage{multirow}
\usepackage{makecell}
\usepackage{slashed}
\usepackage{braket}
\usepackage{bm}
\usepackage{microtype}
\usepackage{needspace}

\begin{document}

\title{Spin-changing semileptonic decays $\Omega^-\to\Xi^0\ell^-\bar{\nu}_\ell$ and $\Omega_c^0\to\Omega^-\ell^+\nu_\ell$ in a relativistic quark model}

\author{Ru-Hui Ni}
%\email{niruhui@ucas.ac.cn}
\affiliation{School of Physical Sciences, University of Chinese Academy of Sciences, Beijing 100049, China}
\author{Zhen-Yang Wang}
%\email{wangzhenyang@nbu.edu.cn}
\affiliation{Physics Department, Ningbo University, Zhejiang 315211, China}
\author{Jia-Jun Wu}
\email[Corresponding author: ]{wujiajun@ucas.ac.cn}
\affiliation{School of Physical Sciences, University of Chinese Academy of Sciences, Beijing 100049, China}
\affiliation{Southern Center for Nuclear-Science Theory (SCNT), Institute of Modern Physics, Chinese Academy of Sciences, Huizhou 516000, China}
\author{Bing-Song Zou}
\email[Corresponding author: ]{zoubs@mail.tsinghua.edu.cn}
\affiliation{Department of Physics, Center for High Energy Physics, State Key Laboratory of Low Dimensional Quantum Physics, Tsinghua University, Beijing 100084, China}

\begin{abstract}
In this work, we study the spin-changing semileptonic decays $\Omega^-\to\Xi^0\ell^-\bar\nu_\ell$ ($J^P=3/2^+\to1/2^+$) and $\Omega_c^0\to\Omega^-\ell^+\nu_\ell$ ($J^P=1/2^+\to3/2^+$) ($\ell=e,\mu$) within a relativistic three-quark model.
Both channels share a common spin-$1$ $ss$ spectator core.
The baryon wave functions are fixed by the mass spectrum beforehand.
Using these wave functions, we systematically predict the decay branching fractions, the transition form factors in both the Adler and unreduced bases, and various differential observables across the physical phase space without introducing additional adjustable parameters.
For $\Omega^-\to\Xi^0\ell^-\bar\nu_\ell$, the calculated electron branching fraction $\mathcal B_e = 3.77\times10^{-3}$ is compatible with the experimental data, and the unobserved muon mode is predicted to be $\mathcal B_\mu = 2.52\times10^{-3}$.
Due to the narrower phase space and kinematic threshold suppression, the lepton flavor universality ratio in the hyperon decay is reduced to $R_{\mu e} = 0.668$.
In contrast, for $\Omega_c^0\to\Omega^-\ell^+\nu_\ell$, this ratio remains around $0.957$, with predicted branching fractions $\mathcal B_e = 6.76\%$ and $\mathcal B_\mu = 6.47\%$.
Furthermore, the forward--backward asymmetry and final baryon longitudinal polarization show opposite signs between the two channels.
This behavior directly reflects their contrasting helicity selections governed by the reversed spin-parity $1/2^+\leftrightarrow 3/2^+$ transitions.
Our predictions for the transition form factors and decay observables may provide useful references for future lattice QCD calculations and experimental tests.
\end{abstract}


\maketitle

\section{Introduction}
\label{sec:intro}

Semileptonic decays of baryons provide an ideal platform to extract the Cabibbo--Kobayashi--Maskawa (CKM) matrix elements, test lepton flavor universality, and explore hadron internal structures.
The ordinary spin-$1/2\to1/2$ transitions (such as octet hyperon decays and $\Lambda_c^+\to\Lambda\ell^+\nu_\ell$) have been extensively investigated. In contrast, the spin-changing weak transitions between spin-$1/2$ and spin-$3/2$ baryons remain far less explored.
Unlike ordinary spin-$1/2\to1/2$ decays, which are described by six form factors and often involve a spin singlet ($S=0$) spectator pair, these spin-parity $1/2^+\leftrightarrow3/2^+$ transitions require a spin triplet ($S=1$) spectator core and eight independent vector and axial-vector form factors to parameterize the hadronic weak current.

In the ground state spin-$3/2$ baryon decuplet, the $\Delta$, $\Sigma^*$, and $\Xi^*$ members decay predominantly through strong interactions, and their weak decay branching fractions are therefore extremely small.
The $\Omega^-(sss)$ is the only exception within this multiplet: lying below the $\Xi\bar K$ threshold, it decays exclusively via weak interactions, which allows a direct study of the hyperon semileptonic decay $\Omega^-(sss)\to\Xi^0(uss)\ell^-\bar\nu_\ell$.
Moreover, for charmed baryons, the $\Omega^-(sss)$ can also be produced in the semileptonic decay $\Omega_c^0(css)\to\Omega^-(sss)\ell^+\nu_\ell$.
Both processes share the same spin-$1$ $ss$ spectator pair without flavor mixing, but proceed in opposite transition directions: spin-parity $3/2^+\to1/2^+$ via $s\to u$ and $1/2^+\to3/2^+$ via $c\to s$.

On the experimental side, the charmed decay $\Omega_c^0\to\Omega^-\ell^+\nu_\ell$ was first observed by the CLEO Collaboration~\cite{CLEO:2002imi}, and its branching fraction ratios relative to $\Omega^-\pi^+$ were subsequently measured by the Belle and ALICE Collaborations~\cite{Belle:2021dgc,ALICE:2024xjt}, with the Belle Collaboration also reporting the ratio between the electron and muon modes.
In contrast, experimental knowledge of the hyperon decay $\Omega^-\to\Xi^0\ell^-\bar\nu_\ell$ remains rather scarce: the electron mode compiled in the Review of Particle Physics (RPP)~\cite{ParticleDataGroup:2024cfk} still relies on an early 14-event measurement at the CERN SPS~\cite{BRISTOL-GENEVA-HEIDELBERG-ORSAY-RUTHERFORD-STRASBOURG:1984jku}, while the muon mode remains unobserved.
However, the existing branching fraction data alone cannot separate the individual transition form factors.
Recent progress by the BESIII Collaboration has shown that hyperon semileptonic form factors can be extracted through angular distribution measurements~\cite{BESIII:2026ehc}, and larger data samples from the BESIII, Belle~II, and LHCb Collaborations will help measure these angular observables and search for the unobserved $\Omega^-\to\Xi^0\mu^-\bar\nu_\mu$ mode.

On the theoretical side, to our knowledge, lattice QCD calculations for the $\Omega^-\to\Xi^0$ and $\Omega_c^0\to\Omega^-$ semileptonic decays are not yet available, despite recent progress in related $1/2\to3/2$ transitions such as $\Lambda_c\to\Lambda^*(1520)$, $\Lambda_b\to\Lambda_c^*(2625)$, and $\Lambda_b\to\Lambda^*(1520)$~\cite{Meinel:2021mdj,Meinel:2021rbm,Meinel:2020owd}.
Theoretical studies of these two channels have therefore primarily been carried out within various phenomenological approaches.
For the hyperon decay $\Omega^-\to\Xi^0$, previous calculations based on flavor $\mathrm{SU}(3)$ symmetry~\cite{Finjord:1979pz,Slaughter:1995ix,Wang:2019alu}, baryon chiral perturbation theory (B$\chi$PT)~\cite{Holmberg:2019ltw,Mommers:2022dgw,Flores-Mendieta:2024kvj}, and the chiral soliton ($\chi$SM)~\cite{Yang:2015era} and chiral quark-soliton ($\chi$QSM)~\cite{Suh:2022guw} models mainly focused on the decay rates and axial-vector transition form factors.
For the charmed decay $\Omega_c^0\to\Omega^-$, the form factors and decay observables have been investigated within constituent quark models (CQM)~\cite{Hussain:1990ai,Cheng:1996cs,Pervin:2006ie,Gutsche:2018utw,Zeng:2024yiv}, light-front quark models (LFQM)~\cite{Hsiao:2020gtc,Huang:2021ots,Zhang:2025pde}, light-cone sum rules (LCSR)~\cite{Aliev:2022gxi}, and QCD sum rules (QCDSR)~\cite{Shi:2025ocl}.

In many previous calculations, the transition form factors were obtained only at specific kinematic points (such as $q^2=0$) or within restricted kinematic regions, and then extrapolated to the physical phase space using empirical pole, dipole, or $z$-expansion parameterizations.
Meanwhile, several studies rely on experimental decay rates or adjustable model parameters as inputs, and these different treatments lead to branching fraction predictions for $\Omega_c^0\to\Omega^-\ell^+\nu_\ell$ that differ by more than an order of magnitude.
For these spin-parity $1/2^+\leftrightarrow3/2^+$ transitions involving eight independent form factors, the $\Omega^-\to\Xi^0$ and $\Omega_c^0\to\Omega^-$ decays have also not been studied within a unified dynamical model to clarify how the relativistic recoil and spin-triplet spectator dynamics shape the individual helicity amplitudes.
Therefore, a self-consistent dynamical calculation that directly determines the transition amplitudes and form factors for both channels across the entire physical $q^2$ region is highly desirable.

Our previous studies of spin-$1/2\to1/2$ hyperon and singly charmed baryon semileptonic decays~\cite{Ni:2026arb,Ni:2026bjs} have demonstrated that the relativistic three-quark model (R3QM) provides such a self-consistent framework.
Within this framework, the constituent quark masses and baryon spatial wave functions are fixed beforehand by the baryon mass spectrum, leaving no adjustable parameters in calculating the weak transition amplitudes.
The relativistic recoil of the final baryon is treated with the Bakamjian--Thomas boost, which includes the spatial Jacobian and the Wigner rotations of the constituent quark spins.
Thus, the $q^2$ dependence of the transition matrix elements is directly determined by the wave function overlap and recoil kinematics across the physical region, without relying on empirical $q^2$ extrapolations.

In the present work, we further extend this framework to the spin-parity $1/2^+\leftrightarrow3/2^+$ transitions, focusing on the $\Omega^-\to\Xi^0\ell^-\bar\nu_\ell$ and $\Omega_c^0\to\Omega^-\ell^+\nu_\ell$ semileptonic decays.
By deriving analytic inverse relations for both $3/2^+\to1/2^+$ and $1/2^+\to3/2^+$ transitions, we project the calculated current matrix elements onto the covariant Adler basis~\cite{Adler:1968tw,LlewellynSmith:1971uhs} and the unreduced basis~\cite{Pervin:2006ie,Hsiao:2020gtc,Aliev:2022gxi,Shi:2025ocl,Zeng:2024yiv} to extract the complete set of form factors.
Furthermore, the decay observables, including the differential decay widths, branching fractions, lepton flavor universality ratios $R_{\mu e}$, lepton forward--backward asymmetries $A_{FB}^\ell(q^2)$, and final baryon polarization asymmetries $\alpha_{B_f}(q^2)$, are calculated directly from the dynamical helicity amplitudes.
These predictions may provide a helpful reference for ongoing experimental searches and future lattice QCD simulations of these two channels.

This paper is organized as follows. 
In Sec.~\ref{sec:quarkmodel_calc}, we introduce the theoretical framework of the R3QM. 
In Sec.~\ref{sec:results}, we present the numerical results and discussions. 
Finally, a summary is given in Sec.~\ref{sec:summary}. 
Additional details regarding the baryon wave functions, transition matrices, and form factor $q^2$ distributions are collected in Appendices~\ref{app:configuration_wave_functions}--\ref{app:form_factor_q2}.

\section{Theoretical Framework}
\label{sec:quarkmodel_calc}

\subsection{Transition amplitudes in the R3QM}

For the spin-changing semileptonic decays $\Omega^-\to\Xi^0\ell^-\bar\nu_\ell$ and $\Omega_c^0\to\Omega^-\ell^+\nu_\ell$, the transition amplitude is written as
\begin{align}
	\mathcal{M}_\pm(s_\ell,s_\nu;\lambda_f,\lambda_i) 
	&=
	\frac{G_F V_{\text{CKM}}}{\sqrt{2}}\,\,
	L^\mu_\pm(s_\ell,s_\nu)\,
	g_{\mu\nu}\,
	H^\nu(\lambda_f,\lambda_i;P_i,P_f),
	\label{eq:Amplitude}
\end{align}
where the subscript $\pm$ designates the charge of the emitted lepton $\ell^\pm$, $G_F$ is the Fermi coupling constant, and $V_{\text{CKM}}$ is the relevant CKM matrix element, with $V_{\text{CKM}}=V_{us}$ for $\Omega^-\to\Xi^0$ and $V_{cs}$ for $\Omega_c^0\to\Omega^-$.
The indices $s_\ell, s_\nu = \pm 1/2$ denote the spin projections of the charged lepton and neutrino, while $\lambda_i$ and $\lambda_f$ represent the helicities of the initial and final baryons with four-momenta $P_i$ and $P_f$, respectively.

The leptonic currents are given by
\begin{align}
	L_-^\mu(s_\ell,s_\nu)
	&=
	\bar{u}_\ell(p_\ell,s_\ell)\,
	\gamma^\mu(1-\gamma^5)\,
	v_{\bar{\nu}}(p_\nu,s_\nu),
	\nonumber\\
	L_+^\mu(s_\ell,s_\nu)
	&=
	\bar{u}_{\nu}(p_\nu,s_\nu)\,
	\gamma^\mu(1-\gamma^5)\,
	v_\ell(p_\ell,s_\ell),
	\label{eq:leptonic_currents}
\end{align}
where $u$ and $v$ are the Dirac spinors for particle and antiparticle, respectively.
The four momenta of the charged lepton and neutrino are denoted by $p_\ell=(E_\ell,\bm p_\ell)$ and $p_\nu=(E_\nu,\bm p_\nu)$.
In the impulse approximation, the baryon transition matrix element $H^\nu(\lambda_f,\lambda_i;P_i,P_f)$ is obtained from the coherent sum of the one-body weak current over the three constituent quark lines:
\begin{equation}
	H^\nu(\lambda_f,\lambda_i;P_i,P_f)
	=
	\sum_{j=1}^{3}
	\langle B_f(P_f,\lambda_f)\,|\,J^\nu_j(0)\,|\,B_i(P_i,\lambda_i)\rangle ,
\label{eq:H_def}
\end{equation}
where $J^\nu_j(0)$ is the single quark weak current operator acting on the active quark line $j$.

The physical baryons are described by mixtures of the $N_{\mathrm{osc}}\leq2$, $L=0$ oscillator configurations, with the mixing coefficients determined by the baryon mass spectrum~\cite{Ni:2026arb}.
In their rest frames, these physical states are expanded as
\begin{align}
|\Omega_c^0,\lambda\rangle
&=\sum_{\kappa=1}^{4}c_\kappa^{\Omega_c,1/2}
|B_{\Omega_c,\kappa},\lambda\rangle,
\nonumber\\
|\Omega^-,\lambda\rangle
&=\sum_{\kappa=1}^{2}c_\kappa^{\Omega,3/2}
|B_{\Omega,\kappa},\lambda\rangle,
\nonumber\\
|\Xi^0,\lambda\rangle
&=\sum_{\kappa=1}^{3}c_\kappa^{\Xi,1/2}
|B_{\Xi,\kappa},\lambda\rangle,
\label{eq:spinchange_cfg_states}
\end{align}
where $\kappa$ labels the internal configuration basis state with baryon spin $J$, and the mixing coefficients satisfy the normalization condition $\sum_\kappa|c_\kappa^{B,J}|^2=1$.
The configuration wave functions, including their spin, flavor, and spatial components, are given in Appendix~\ref{app:configuration_wave_functions}.

Substituting these state expansions into the one-body current sum gives~\cite{Ni:2026arb,Ni:2026bjs}
\begin{align}
&H^\nu(\lambda_f,\lambda_i;P_i,P_f)
\nonumber\\
&=\sqrt{2E_i\,2E_f}
\sum_{\kappa_f,\kappa_i}
\left(c_{\kappa_f}^{B_f,J_f}\right)^*
c_{\kappa_i}^{B_i,J_i}
\nonumber\\
&\quad\times\sum_{j=1}^{3}
\int\frac{d^3\bm k_\rho}{(2\pi)^3}
\frac{d^3\bm k_\lambda}{(2\pi)^3}
\frac{\sqrt{\mathcal J_f(\{\bm p'_a\};\bm P_f)}}{\sqrt{4e_je'_j}}
\nonumber\\
&\quad\times
\left(\prod_{r\ne j}\mathcal W_r\right)
\sum_{s',s}
\left[\mathcal G_{\kappa_f\kappa_i}^{fi}(j)\right]_{s's}(\lambda_f,\lambda_i)
[\mathcal O^\nu_{W,j}]^{s's}.
\label{eq:master_integral}
\end{align}
where $\sqrt{2E_i\,2E_f}$ is the covariant normalization factor of the external baryons, and $r\ne j$ denotes the two spectator quark lines.
Here, $e_j=\sqrt{m_{q_i}^2+\bm p_j^2}$ and $e'_j=\sqrt{m_{q_f}^2+\bm p^{\prime 2}_j}$ are the energies of the active initial and final constituent quarks, $\mathcal W_r$ is the spectator spin overlap, and $(\bm k_\rho,\bm k_\lambda)$ [$(\bm k'_\rho,\bm k'_\lambda)$] represent the Jacobi relative momenta of the initial [final] three-quark system.
The transition kernel $\left[\mathcal G_{\kappa_f\kappa_i}^{fi}(j)\right]_{s's}(\lambda_f,\lambda_i)$ incorporates the spatial wave functions and the spin--flavor matrix elements between the initial configuration $\kappa_i$ and final configuration $\kappa_f$, while $[\mathcal O^\nu_{W,j}]^{s's}$ denotes the spin-space matrix elements of the Wigner-rotated single-quark weak current.

The hadronic transition amplitude in Eq.~\eqref{eq:master_integral} is computed in the rest frame of the initial baryon with four momentum $P_i=(M_i,\bm 0)$, where the recoiling daughter baryon carries four momentum $P_f=(E_f,\bm P_f)$ with energy $E_f=\sqrt{M_f^2+|\bm P_f|^2}$ and momentum magnitude $|\bm P_f|=\lambda^{1/2}(M_i^2, M_f^2, q^2)/(2M_i)$.
Here, $q\equiv P_i-P_f=p_\ell+p_\nu$ is the four momentum transfer and $\lambda(a,b,c)\equiv a^2+b^2+c^2-2ab-2bc-2ca$ is the K\"all\'en triangle function.
The recoiling final baryon is described by applying the Bakamjian--Thomas boost to the wave function defined in its rest frame~\cite{Bakamjian:1953kh,Faustov:1972rp}.
This relativistic boost introduces the Jacobian factor $\sqrt{\mathcal J_f(\{\bm p'_a\};\bm P_f)}$, where $\{\bm p'_a\}$ ($a=1,2,3$) denotes the constituent quark momenta of the final baryon in the calculation frame.
The constituent momentum mapping, recoil Jacobian, and Wigner rotations are given in our previous works~\cite{Ni:2026arb,Ni:2026bjs}.

The Wigner-rotated current factor on line $j$ in Eq.~\eqref{eq:master_integral} is given by
\begin{equation}
	[\mathcal{O}^\nu_{W,j}]^{s's}
	=
	\Bigl[
	D^\dagger(\bm{k}'_j,\bm{P}_f;m_{q_f},M_f)\,
	\mathcal{O}^\nu(\bm{p}'_j,\bm{p}_j)\,
	D(\bm{k}_j,\bm{P}_i;m_{q_i},M_i)
	\Bigr]^{s's},
	\label{eq:Gamma_eff_full}
\end{equation}
where $D(\bm k,\bm P;m,M)$ and $\mathcal{O}^\nu(\bm{p}'_j,\bm{p}_j)$ are $2\times 2$ matrices in the constituent-quark spin space ($s',s=\uparrow,\downarrow$). Here, $D(\bm k,\bm P;m,M)$ is the Wigner rotation matrix for a constituent quark of mass $m$ when a baryon of mass $M$ is boosted from rest to momentum $\bm P$, with $\bm k$ denoting the constituent momentum in the baryon rest frame.
The matrix $D(\bm k_j,\bm P_i;m_{q_i},M_i)$ transforms the initial active quark spin from the initial baryon rest frame to the calculation frame, while $D^\dagger(\bm k'_j,\bm P_f;m_{q_f},M_f)$ transforms the final active quark spin from the calculation frame to the final baryon rest frame.
The operator $\mathcal O^\nu(\bm{p}'_j,\bm{p}_j)$ between the two rotations is the one-body $V-A$ current for the weak transition $q_i\to q_f$ on line $j$, whose spin-space matrix elements are given by
\begin{equation}
	[\mathcal{O}^\nu(\bm{p}'_j,\bm{p}_j)]^{s's}
	=
	\bar{u}_{q_f}(p'_j,s')\,
	\gamma^\nu(1-\gamma^5)\,
	u_{q_i}(p_j,s),
	\label{eq:quark_va_current}
\end{equation}
where $u_{q_i}(p_j,s)$ and $\bar{u}_{q_f}(p'_j,s')$ are the constituent quark Dirac spinors with spin projections $s,s'=\uparrow,\downarrow$.
For a spectator quark ($r\ne j$) with mass $m_r$, $\bm p'_r=\bm p_r$ in the calculation frame, and the normalized spin overlap is given by $\mathcal W_r = \tfrac{1}{2}\,\mathrm{Tr}\left[D^\dagger(\bm k'_r,\bm P_f;m_r,M_f)\,D(\bm k_r,\bm P_i;m_r,M_i)\right]$, where $D(\bm k_r,\bm P_i;m_r,M_i)=\mathbf 1$ in the initial baryon rest frame.

The transition kernel $\left[\mathcal G_{\kappa_f\kappa_i}^{fi}(j)\right]_{s's}(\lambda_f,\lambda_i)$ on the active quark line $j$ evaluates the matrix element between the initial configuration state $|B_{i,\kappa_i},\lambda_i\rangle$ and final configuration state $|B_{f,\kappa_f},\lambda_f\rangle$,
\begin{equation}
	\left[\mathcal G_{\kappa_f\kappa_i}^{fi}(j)\right]_{s's}(\lambda_f,\lambda_i)
	=
	\left\langle
	B_{f,\kappa_f},\lambda_f
	\left|\hat F_j^{q_fq_i}\hat S_j^{s's}\right|
	B_{i,\kappa_i},\lambda_i
	\right\rangle,
	\label{eq:spin_flavor_operator}
\end{equation}
where $\hat F_j^{q_fq_i}=\hat b_{q_f}^\dagger(j)\hat b_{q_i}(j)$ changes the active quark flavor from $q_i$ to $q_f$, and $\hat S_j^{s's}=|s'\rangle_j\,{}_j\langle s|$ changes its spin projection from $s$ to $s'$.
Because the operator $\hat F_j^{q_fq_i}\hat S_j^{s's}$ acts solely on the spin and flavor degrees of freedom, the spatial wave functions remain unintegrated as a product within the transition kernel.
The transition matrices and configuration kernels are collected in Appendix~\ref{app:transition_matrices}.

\subsection{Form factor extraction}

The transition form factors can be extracted by matching the calculated hadronic matrix elements $H^\nu(\lambda_f,\lambda_i;P_i,P_f)$ to the Lorentz-covariant tensor decompositions in the initial baryon rest frame.
Because the spin-$3/2$ Rarita--Schwinger vector--spinor describes the final state in $\Omega_c^0\to\Omega^-$ [$\bar u_\alpha(P_f,\lambda_f)$] but the initial state in $\Omega^-\to\Xi^0$ [$u_\alpha(P_i,\lambda_i)$], the component projection relations differ between the two processes.
In what follows, we detail the formulation for the spin-parity $1/2^+\to3/2^+$ decay $\Omega_c^0\to\Omega^-$, and summarize the corresponding relations for $\Omega^-\to\Xi^0$ in Appendix~\ref{sec:spinchange_ff_31_light}.

To invert the form factors, we decompose the hadronic weak current into its vector and axial-vector parts,
\begin{equation}
	J_{\mathrm{had}}^\nu=J_V^\nu-J_A^\nu,
\end{equation}
with the corresponding baryon matrix elements defined by
\begin{equation}
	H_{V/A}^\nu(\lambda_f,\lambda_i;P_i,P_f)
	\equiv
	\langle B_f(P_f,\lambda_f)|J_{V/A}^\nu(0)|B_i(P_i,\lambda_i)\rangle ,
	\label{eq:HVHA_def_spinchange}
\end{equation}
such that $H^\nu=H_V^\nu-H_A^\nu$.
In the initial baryon rest frame, we choose the momentum of the recoiling final baryon along the $+z$ axis, $\bm P_f=(0,0,|\bm P_f|)$.
The energy transfer $\Delta$ and the scalar invariants $\omega_i$ and $\omega_f$ appearing in the covariant tensors are given by
\begin{align}
	\Delta
	&\equiv
	M_i-E_f, \nonumber\\
	\omega_i
	&\equiv
	q\!\cdot\!P_i=M_i\Delta, \nonumber\\
	\omega_f 
	&\equiv
	q\!\cdot\!P_f=M_iE_f-M_f^2 ,
	\label{eq:spinchange_omega_def}
\end{align}
while the recoiling baryon energy, momentum, and spinor factors are
\begin{align}
	E_f
	&=
	\frac{M_i^2+M_f^2-q^2}{2M_i},
	&
	|\bm{P}_f|
	&=
	\frac{\lambda^{1/2}(M_i^2,M_f^2,q^2)}{2M_i},
	\nonumber\\
	R
	&=
	\frac{|\bm{P}_f|}{E_f+M_f},
	&
	\mathcal N
	&=
	\sqrt{2M_i(E_f+M_f)}.
	\label{eq:spinchange_projection_kinematics}
\end{align}
%with the K\"all\'en kinematic function $\lambda(a,b,c)=a^2+b^2+c^2-2ab-2ac-2bc$.
%
In this frame, the momentum transfer and its contraction with the Dirac matrices take the explicit forms $q^\mu=(\Delta,0,0,-|\bm P_f|)$ and $\slashed q=\Delta\gamma^0+|\bm P_f|\gamma^3$.

The spin-$3/2$ Rarita--Schwinger vector--spinor with four-momentum $P$ and helicity $\lambda$ is constructed by coupling a spin-$1$ polarization vector to a Dirac spinor~\cite{Rarita:1941mf}:
\begin{equation}
	u_\alpha(P,\lambda)
	=
	\sum_{\lambda_V,s_D}
	\langle 1,\lambda_V;\tfrac12,s_D|\tfrac32,\lambda\rangle\,
	\epsilon_\alpha(P,\lambda_V)\,u(P,s_D),
	\label{eq:spinchange_rs_expansion_31}
\end{equation}
where $\lambda_V$ and $s_D$ denote the spin projections of the vector and Dirac components, respectively.
In the baryon rest frame ($\bm P=\bm 0$), the spin-$1$ polarization vectors are chosen as
\begin{align}
	\epsilon^\alpha(P,\pm1)
	&=
	\frac{1}{\sqrt2}\left(0,\mp1,-i,0\right),
	&
	\epsilon^\alpha(P,0)
	&=
	(0,0,0,1),
\end{align}
which satisfy the transversality and orthonormality conditions
\begin{equation}
	P^\alpha\epsilon_\alpha(P,\lambda_V)=0,\qquad
	\epsilon_\alpha^*(P,\lambda_V)\epsilon^\alpha(P,\lambda'_V)
	=-\delta_{\lambda_V\lambda'_V}.
\end{equation}
Consequently, the constructed Rarita--Schwinger spinor obeys the standard constraints
\begin{equation}
	P^\alpha u_\alpha(P,\lambda)=0,
	\qquad
	\gamma^\alpha u_\alpha(P,\lambda)=0.
	\label{eq:spinchange_rs_constraints_31}
\end{equation}
For the initial $\Omega^-$ in $\Omega^-\to\Xi^0$, these rest-frame expressions apply directly with $P=P_i$.
For the recoiling $\Omega^-$ in $\Omega_c^0\to\Omega^-$ moving along the $+z$ axis with $P_f=(E_f,0,0,|\bm P_f|)$, the transverse polarization vectors remain invariant, while the longitudinal component is boosted to $\epsilon^\alpha(P_f,0)=(|\bm P_f|/M_f,0,0,E_f/M_f)$.

\subsubsection{Adler form factor basis}

For the spin-parity $1/2^+\to3/2^+$ transition $\Omega_c^0\to\Omega^-$, the vector and axial-vector hadronic matrix elements in the Adler parameterization~\cite{Adler:1968tw,LlewellynSmith:1971uhs,Schreiner:1973mj,Liu:1995bu,Lalakulich:2005cs,Hernandez:2007qq,Hernandez:2010bx} are given by
\begin{widetext}
\begin{align}
H_V^\nu(\lambda_f,\lambda_i;P_i,P_f)
&=
\bar u_\alpha(P_f,\lambda_f)
\Bigg[
\frac{\mathcal C_3^V(q^2)}{M}
\left(g^{\alpha\nu}\slashed q-q^\alpha\gamma^\nu\right)
+
\frac{\mathcal C_4^V(q^2)}{M^2}
\left(g^{\alpha\nu}q\!\cdot\!P_f-q^\alpha P_f^\nu\right)
\nonumber\\
&\quad
+
\frac{\mathcal C_5^V(q^2)}{M^2}
\left(g^{\alpha\nu}q\!\cdot\!P_i-q^\alpha P_i^\nu\right)
+
\mathcal C_6^V(q^2)g^{\alpha\nu}
\Bigg]
\gamma^5 u(P_i,\lambda_i),
\label{eq:spinchange_vector_current_12to32_charm}
\\
H_A^\nu(\lambda_f,\lambda_i;P_i,P_f)
&=
\bar u_\alpha(P_f,\lambda_f)
\Bigg[
\frac{\mathcal C_3^A(q^2)}{M}
\left(g^{\alpha\nu}\slashed q-q^\alpha\gamma^\nu\right)
+
\frac{\mathcal C_4^A(q^2)}{M^2}
\left(g^{\alpha\nu}q\!\cdot\!P_f-q^\alpha P_f^\nu\right)
\nonumber\\
&\quad
+
\mathcal C_5^A(q^2)g^{\alpha\nu}
+
\frac{\mathcal C_6^A(q^2)}{M^2}q^\alpha q^\nu
\Bigg]
u(P_i,\lambda_i).
\label{eq:spinchange_axial_current_12to32_charm}
\end{align}
\end{widetext}
In the above expressions, the mass scale is chosen as $M=M_i$.
For the vector current, the tensor structures associated with $\mathcal C_3^V$, $\mathcal C_4^V$, and $\mathcal C_5^V$ are manifestly transverse to $q_\nu$.
Consequently, the current divergence is determined solely by the $\mathcal C_6^V$ term, $q_\nu H_V^\nu = \mathcal C_6^V(q^2)\bar u_\alpha(P_f,\lambda_f)q^\alpha\gamma^5 u(P_i,\lambda_i)$.
In the exact conserved vector current (CVC) limit, $q_\nu H_V^\nu=0$ requires $\mathcal C_6^V(q^2)=0$.
However, quark mass differences break flavor symmetry in flavor-changing transitions.
We therefore retain $\mathcal C_6^V$ in the general decomposition and calculate it directly from the model helicity amplitudes, without imposing $\mathcal C_6^V(q^2)=0$ \emph{a priori}.

For the helicity amplitude inversion of the form factors, we employ the four independent amplitudes $H_{V/A}^1(\tfrac32,\tfrac12)$, $H_{V/A}^1(\tfrac12,-\tfrac12)$, $H_{V/A}^0(\tfrac12,\tfrac12)$, and $H_{V/A}^3(\tfrac12,\tfrac12)$ for both vector and axial-vector currents, where the superscript $\nu=0,1,3$ labels the Cartesian component of $H_{V/A}^\nu(\lambda_f,\lambda_i;P_i,P_f)$ at fixed baryon helicities and the momentum arguments are suppressed.
The projection coefficients are fixed by contracting the Rarita--Schwinger polarization vectors and evaluating the Dirac bilinears.
For example, the transverse vector amplitude $H_V^1(\tfrac32,\tfrac12)$ involves $\bar u_\alpha(P_f,\tfrac32)=\epsilon_\alpha^*(P_f,+1)\bar u(P_f,\tfrac12)$, with the relevant Dirac bilinears
\begin{align}
	\bar u(P_f,\tfrac12)\gamma^5u(P_i,\tfrac12) &= -\mathcal N R,
	\nonumber \\
	\bar u(P_f,\tfrac12)\slashed q\gamma^5u(P_i,\tfrac12) &= \mathcal N R(M_i+M_f),
	\label{eq:spinchange_bilinears_example}
\end{align}
where $\mathcal N$ and $R$ are defined in Eq.~\eqref{eq:spinchange_projection_kinematics}, giving $\mathcal N R=|\bm P_f|\sqrt{2M_i/(E_f+M_f)}$.
Because the transverse polarization vector satisfies $q^\alpha\epsilon_\alpha^*(P_f,+1)=0$ and $g^{\alpha1}\epsilon_\alpha^*(P_f,+1)=-1/\sqrt2$, all $q^\alpha$ structures in Eq.~\eqref{eq:spinchange_vector_current_12to32_charm} vanish identically.
The $\mathcal C_3^V$, $\mathcal C_4^V$, $\mathcal C_5^V$, and $\mathcal C_6^V$ terms in $H_V^1(\tfrac32,\tfrac12)$ thus contribute
$-\frac{\mathcal N R}{\sqrt2}\frac{M_i+M_f}{M}\mathcal C_3^V(q^2)$,
$\frac{\mathcal N R}{\sqrt2}\frac{\omega_f}{M^2}\mathcal C_4^V(q^2)$,
$\frac{\mathcal N R}{\sqrt2}\frac{\omega_i}{M^2}\mathcal C_5^V(q^2)$,
and $\frac{\mathcal N R}{\sqrt2}\mathcal C_6^V(q^2)$, respectively.
The remaining components are obtained by the same spinor algebra.

Collecting all components, the four independent helicity amplitudes for the vector and axial-vector currents are given by
\begin{widetext}
\begin{align}
H_V^1\!\left(\tfrac32,\tfrac12\right)
&=
-\frac{\mathcal N R}{\sqrt2}
\Biggl[
\frac{M_i+M_f}{M}\mathcal C_3^V(q^2)
 -
\frac{\omega_f}{M^2}\mathcal C_4^V(q^2)
-\frac{\omega_i}{M^2}\mathcal C_5^V(q^2)
 -
\mathcal C_6^V(q^2)
\Biggr],
\\
H_V^1\!\left(\tfrac12,-\tfrac12\right)
&=
\frac{\mathcal N R}{\sqrt6}
\Biggl[
\frac{M_i+M_f}{M}\mathcal C_3^V(q^2)
 -
\frac{\omega_f}{M^2}\mathcal C_4^V(q^2)
-\frac{\omega_i}{M^2}\mathcal C_5^V(q^2)
 -
\mathcal C_6^V(q^2)
\Biggr]
 -
\sqrt{\frac23}\,
\frac{\mathcal N M_i|\bm P_f|}{MM_f}\mathcal C_3^V(q^2),
\\
H_V^0\!\left(\tfrac12,\tfrac12\right)
&=
\sqrt{\frac23}\,
\frac{\mathcal N R|\bm P_f|}{M_f}
\Biggl[
\frac{M_f}{M}\mathcal C_3^V(q^2)
 +
\frac{M_f^2}{M^2}\mathcal C_4^V(q^2)
 +
\frac{M_iE_f}{M^2}\mathcal C_5^V(q^2)
 -
\mathcal C_6^V(q^2)
\Biggr],
\label{eq:spinchange_vector_components_12to32_charm}
\\
H_V^3\!\left(\tfrac12,\tfrac12\right)
&=
-\sqrt{\frac23}\,
\frac{\mathcal N R}{M_f}
\Biggl\{
\Delta
\Biggl[
\frac{M_f}{M}\mathcal C_3^V(q^2)
 +
\frac{M_f^2}{M^2}\mathcal C_4^V(q^2)
 +
\frac{M_iE_f}{M^2}\mathcal C_5^V(q^2)
 -
\mathcal C_6^V(q^2)
\Biggr]
 +
M_i\mathcal C_6^V(q^2)
\Biggr\}.
\end{align}
\begin{align}
H_A^1\!\left(\tfrac32,\tfrac12\right)
&=
-\frac{\mathcal N}{\sqrt2}
\Biggl[
\frac{M_i-M_f}{M}\mathcal C_3^A(q^2)
 +
\frac{\omega_f}{M^2}\mathcal C_4^A(q^2)
 +
\mathcal C_5^A(q^2)
\Biggr],
\\
H_A^1\!\left(\tfrac12,-\tfrac12\right)
&=
-\frac{\mathcal N}{\sqrt6}
\Biggl[
\frac{M_i-M_f}{M}\mathcal C_3^A(q^2)
 +
\frac{\omega_f}{M^2}\mathcal C_4^A(q^2)
 +
\mathcal C_5^A(q^2)
\Biggr]
 -
\sqrt{\frac23}\,
\frac{\mathcal N R M_i|\bm P_f|}{MM_f}\mathcal C_3^A(q^2),
\\
H_A^0\!\left(\tfrac12,\tfrac12\right)
&=
\sqrt{\frac23}\,
\frac{\mathcal N|\bm P_f|}{M_f}
\Biggl[
-\frac{M_f}{M}\mathcal C_3^A(q^2)
 -
\frac{M_f^2}{M^2}\mathcal C_4^A(q^2)
 +
\mathcal C_5^A(q^2)
 +
\frac{M_i\Delta}{M^2}\mathcal C_6^A(q^2)
\Biggr],
\\
H_A^3\!\left(\tfrac12,\tfrac12\right)
&=
\sqrt{\frac23}\,
\mathcal N
\Biggl[
\frac{\Delta}{M}\mathcal C_3^A(q^2)
 +
\frac{\Delta M_f}{M^2}\mathcal C_4^A(q^2)
+\frac{E_f}{M_f}\mathcal C_5^A(q^2)
 -
\frac{M_i|\bm P_f|^2}{M^2M_f}\mathcal C_6^A(q^2)
\Biggr].
\label{eq:spinchange_axial_components_12to32_charm}
\end{align}
\end{widetext}

Solving the above linear systems, the inverse relations for the Adler form factors are given by
\begin{widetext}
\begin{align}
\mathcal C_3^V(q^2)
&=
 -
\frac{MM_f}{\sqrt2\,\mathcal N\,M_i|\bm P_f|}
\Biggl[
\sqrt3\,H_V^1\!\left(\tfrac12,-\tfrac12\right)
 +
H_V^1\!\left(\tfrac32,\tfrac12\right)
\Biggr],
\label{eq:spinchange_C3V_12to32_charm}
\\
\mathcal C_6^V(q^2)
&=
-\frac{1}{M_i}\sqrt{\frac32}
\Biggl[
\frac{M_f}{\mathcal N R}\,
H_V^3\!\left(\tfrac12,\tfrac12\right)
 +
\frac{M_f\Delta}{\mathcal N R|\bm P_f|}\,
H_V^0\!\left(\tfrac12,\tfrac12\right)
\Biggr],
\label{eq:spinchange_C6V_12to32_charm}
\\
\mathcal C_4^V(q^2)
&=
\frac{M}{M_i|\bm P_f|^2}
\Biggl[
M_i(E_f+M_f)\mathcal C_3^V(q^2)
 -
MM_i\mathcal C_6^V(q^2)
\nonumber\\
&\qquad\qquad
 -
\sqrt{\frac32}\,
\frac{MM_f\Delta}{\mathcal N R|\bm P_f|}\,
H_V^0\!\left(\tfrac12,\tfrac12\right)
 +
\frac{\sqrt2\,ME_f}{\mathcal N R}\,
H_V^1\!\left(\tfrac32,\tfrac12\right)
\Biggr],
\label{eq:spinchange_C4V_12to32_charm}
\\
\mathcal C_5^V(q^2)
&=
\frac{M}{M_i^2|\bm P_f|^2}
\Biggl[
-M_iM_f(E_f+M_f)\mathcal C_3^V(q^2)
 +
MM_iE_f\mathcal C_6^V(q^2)
\nonumber\\
&\qquad\qquad
 -
\frac{\sqrt2\,MM_f^2}{\mathcal N R}\,
H_V^1\!\left(\tfrac32,\tfrac12\right)
 +
\sqrt{\frac32}\,
\frac{M\omega_fM_f}{\mathcal N R|\bm P_f|}\,
H_V^0\!\left(\tfrac12,\tfrac12\right)
\Biggr],
\label{eq:spinchange_C5V_12to32_charm}
\end{align}
\begin{align}
\mathcal C_3^A(q^2)
&=
 -
\frac{MM_f}{\sqrt2\,\mathcal N R\,M_i|\bm P_f|}
\Biggl[
\sqrt3\,H_A^1\!\left(\tfrac12,-\tfrac12\right)
 -
H_A^1\!\left(\tfrac32,\tfrac12\right)
\Biggr],
\label{eq:spinchange_C3A_12to32_charm}
\\
\mathcal C_4^A(q^2)
&=
-\frac{M}{M_i^2|\bm P_f|^2}
\Biggl[
M_i(E_f-M_f)(M_i+M_f)\mathcal C_3^A(q^2)
 +
\sqrt{\frac32}\,
\frac{MM_f|\bm P_f|}{\mathcal N}\,
H_A^0\!\left(\tfrac12,\tfrac12\right)
\nonumber\\
&\qquad\qquad
 +
\frac{\sqrt2\,M\omega_f}{\mathcal N}\,
H_A^1\!\left(\tfrac32,\tfrac12\right)
 +
\sqrt{\frac32}\,
\frac{MM_f\Delta}{\mathcal N}\,
H_A^3\!\left(\tfrac12,\tfrac12\right)
\Biggr],
\label{eq:spinchange_C4A_12to32_charm}
\\
\mathcal C_5^A(q^2)
&=
 -
\frac{\sqrt2}{\mathcal N}\,
H_A^1\!\left(\tfrac32,\tfrac12\right)
 -
\frac{M_i-M_f}{M}\,\mathcal C_3^A(q^2)
 -
\frac{\omega_f}{M^2}\,\mathcal C_4^A(q^2),
\label{eq:spinchange_C5A_12to32_charm}
\\
\mathcal C_{6,\mathrm{np}}^A(q^2)
&=
\frac{M}{M_i^2|\bm P_f|^2}
\Biggl[
M_iM_f(E_f-M_f)\mathcal C_3^A(q^2)
 -
\frac{\sqrt2\,MM_f^2}{\mathcal N}\,
H_A^1\!\left(\tfrac32,\tfrac12\right)
\nonumber\\
&\qquad\qquad
 +
\sqrt{\frac32}\,
\frac{MM_f|\bm P_f|}{\mathcal N}\,
H_A^0\!\left(\tfrac12,\tfrac12\right)
 -
\sqrt{\frac32}\,
\frac{ME_fM_f}{\mathcal N}\,
H_A^3\!\left(\tfrac12,\tfrac12\right)
\Biggr].
\label{eq:spinchange_C6A_np_12to32_charm}
\end{align}
\end{widetext}
The inversion relations in Eqs.~\eqref{eq:spinchange_C3V_12to32_charm}--\eqref{eq:spinchange_C6A_np_12to32_charm} are valid at nonzero recoil, where the four helicity amplitudes are linearly independent.
Because the inversion brings $1/|\bm P_f|$ and $1/|\bm P_f|^2$ factors into the denominators, these relations cannot be evaluated directly at $|\bm P_f|=0$ where the amplitudes become degenerate.
The endpoint values of the form factors are therefore extracted via the smooth limit $|\bm P_f|\to 0$.

In the impulse approximation, the direct inversion in Eq.~\eqref{eq:spinchange_C6A_np_12to32_charm} determines only the smooth non-pole overlap $\mathcal C_{6,\mathrm{np}}^A(q^2)$, without the intermediate pseudoscalar meson pole.
To determine this pole contribution, we consider the divergence of the axial-vector current.
Because the $\mathcal C_3^A$ and $\mathcal C_4^A$ terms in Eq.~\eqref{eq:spinchange_axial_current_12to32_charm} are transverse to $q_\nu$, the current divergence reduces to
\begin{align}
q_\nu H_A^\nu
=
\left(
\mathcal C_5^A(q^2)
+
\frac{q^2}{M^2}\mathcal C_6^A(q^2)
\right)
\bar u_\alpha(P_f,\lambda_f)q^\alpha u(P_i,\lambda_i).
\label{eq:spinchange_axial_divergence_12to32_charm}
\end{align}
According to the partially conserved axial-vector current (PCAC) hypothesis, this divergence is dominated by the pseudoscalar meson pole~\cite{Hernandez:2007qq,Geng:2008bm}.

Under pseudoscalar pole dominance, the intermediate meson ($\mathcal P=D_s$ for $c\to s$) couples to the longitudinal tensor structure $q^\alpha q^\nu$ in Eq.~\eqref{eq:spinchange_axial_current_12to32_charm}.
Using the generalized Goldberger--Treiman relation, the pole term in $\mathcal C_6^A(q^2)$ is related to the leading axial form factor $\mathcal C_5^A(q^2)$ by~\cite{Lalakulich:2005cs,Hernandez:2007qq,Hernandez:2010bx,Geng:2008bm}
\begin{equation}
\mathcal C_6^A(q^2)
\simeq
\frac{M^2\,\mathcal C_5^A(q^2)}{m_{\mathcal P}^2-q^2},
\label{eq:spinchange_C6A_pole_12to32_charm}
\end{equation}
with $m_{\mathcal P}=m_{D_s}$ for $\Omega_c^0\to\Omega^-$.
We adopt the pole expression in Eq.~\eqref{eq:spinchange_C6A_pole_12to32_charm} for $\mathcal C_6^A(q^2)$ in place of the non-pole overlap $\mathcal C_{6,\mathrm{np}}^A(q^2)$.

For the light-flavor transition $\Omega^-\to\Xi^0$, the corresponding prescription adopts $m_{\mathcal P}=m_K$, as given in Appendix~\ref{sec:spinchange_ff_31_light}.
Although the $D_s$ pole in $\Omega_c^0\to\Omega^-$ lies farther above the physical region than the kaon pole in $\Omega^-\to\Xi^0$, its contribution remains significantly larger than the non-pole overlap $\mathcal C_{6,\mathrm{np}}^A(q^2)$ across the physical phase space.
In our calculation, the decay widths and angular observables are evaluated directly from the quark-model transition current in Eq.~\eqref{eq:master_integral}; the pole replacement is used only when presenting the form factors.
It should be emphasized that the contribution of the longitudinal $\mathcal C_6^A(q^2)$ term is suppressed by $m_\ell^2$ due to $q^\nu L_\nu \propto m_\ell$, rendering these observables practically insensitive to this pole.

\subsubsection{Unreduced form factor basis}

The $\Omega_c^0\to\Omega^-$ weak transition matrix elements are also widely parametrized in the unreduced $\mathcal F_i^{V/A}$ basis~\cite{Pervin:2006ie,Hsiao:2020gtc,Aliev:2022gxi,Shi:2025ocl,Zeng:2024yiv}:
\begin{widetext}
\begin{align}
H_V^\nu
&=
\bar u_\alpha(P_f,\lambda_f)
\Bigg(
g^{\alpha\nu}\mathcal F_1^V
+\gamma^\nu\frac{P_i^\alpha}{M}\mathcal F_2^V
+\frac{P_i^\alpha P_f^\nu}{M^2}\mathcal F_3^V
+\frac{P_i^\alpha q^\nu}{M^2}\mathcal F_4^V
\Bigg)
\gamma^5 u(P_i,\lambda_i),
\label{eq:spinchange_F_basis_13_vector}
\\
H_A^\nu
&=
\bar u_\alpha(P_f,\lambda_f)
\Bigg(
g^{\alpha\nu}\mathcal F_1^A
+\gamma^\nu\frac{P_i^\alpha}{M}\mathcal F_2^A
+\frac{P_i^\alpha P_f^\nu}{M^2}\mathcal F_3^A
+\frac{P_i^\alpha q^\nu}{M^2}\mathcal F_4^A
\Bigg)
u(P_i,\lambda_i).
\label{eq:spinchange_F_basis_13_axial}
\end{align}
\end{widetext}

Although the tensor structures in Eqs.~\eqref{eq:spinchange_F_basis_13_vector} and \eqref{eq:spinchange_F_basis_13_axial} differ from the Adler basis, both schemes parametrize the same on-shell matrix element through four independent vector and four axial-vector form factors.
The four fixed helicity components used in the Adler projection, $H_{V/A}^1(\tfrac32,\tfrac12)$, $H_{V/A}^1(\tfrac12,-\tfrac12)$, $H_{V/A}^0(\tfrac12,\tfrac12)$, and $H_{V/A}^3(\tfrac12,\tfrac12)$, likewise form a complete linear system for $\mathcal F_{1,2,3,4}^{V/A}$.
Projecting the unreduced currents onto these components determines $\mathcal F_{1,2,3,4}^{V/A}(q^2)$ directly from the model helicity amplitudes, without imposing CVC or the pseudoscalar pole prescription \emph{a priori}.

Solving these linear equations for the vector and axial-vector currents, the inversion relations are given by
\begin{widetext}
\begin{align}
\mathcal F_1^V(q^2)
&=
\frac{\sqrt2}{\mathcal N R}\,
H_V^1\!\left(\tfrac32,\tfrac12\right),
\label{eq:spinchange_F1V_12to32}
\\
\mathcal F_2^V(q^2)
&=
\frac{M_f}{2(E_f+M_f)\mathcal N R}
\Biggl[
\sqrt2\,H_V^1\!\left(\tfrac32,\tfrac12\right)
 +
\sqrt6\,H_V^1\!\left(\tfrac12,-\tfrac12\right)
\Biggr],
\label{eq:spinchange_F2V_12to32}
\\
\mathcal F_3^V(q^2)
&=
-\sqrt{\frac32}\,
\frac{M_f\mathcal N}{2M|\bm P_f|^2}
H_V^0\!\left(\tfrac12,\tfrac12\right)
-\mathcal F_1^V(q^2)+\mathcal F_2^V(q^2)
\nonumber\\
&\quad
 -
\frac{\Delta}{|\bm P_f|^2}
\Biggl[
\sqrt{\frac32}\,
\frac{M_f}{\mathcal N R}\,
H_V^3\!\left(\tfrac12,\tfrac12\right)
 +
E_f\mathcal F_1^V(q^2)
 -
(E_f+M_f)\mathcal F_2^V(q^2)
\Biggr],
\\
\mathcal F_4^V(q^2)
&=
-\sqrt{\frac32}\,
\frac{M_f\mathcal N}{2M|\bm P_f|^2}
H_V^0\!\left(\tfrac12,\tfrac12\right)
-\mathcal F_1^V(q^2)+\mathcal F_2^V(q^2)
\nonumber\\
&\quad
 +
\frac{E_f}{|\bm P_f|^2}
\Biggl[
\sqrt{\frac32}\,
\frac{M_f}{\mathcal N R}\,
H_V^3\!\left(\tfrac12,\tfrac12\right)
 +
E_f\mathcal F_1^V(q^2)
 -
(E_f+M_f)\mathcal F_2^V(q^2)
\Biggr].
\end{align}
\begin{align}
\mathcal F_1^A(q^2)
&=
-\frac{\sqrt2}{\mathcal N}\,
H_A^1\!\left(\tfrac32,\tfrac12\right),
\label{eq:spinchange_F1A_12to32}
\\
\mathcal F_2^A(q^2)
&=
\frac{M_f(E_f+M_f)}{2\mathcal N|\bm P_f|^2}
\Biggl[
-\sqrt2\,H_A^1\!\left(\tfrac32,\tfrac12\right)
 +
\sqrt6\,H_A^1\!\left(\tfrac12,-\tfrac12\right)
\Biggr],
\\
\mathcal F_3^A(q^2)
&=
\sqrt{\frac32}\,
\frac{M_f}{\mathcal N|\bm P_f|}
H_A^0\!\left(\tfrac12,\tfrac12\right)
-\mathcal F_1^A(q^2)-\mathcal F_2^A(q^2)
\nonumber\\
&\quad
 +
\frac{\Delta}{|\bm P_f|^2}
\Biggl[
\sqrt{\frac32}\,
\frac{M_f}{\mathcal N}\,
H_A^3\!\left(\tfrac12,\tfrac12\right)
 -
E_f\mathcal F_1^A(q^2)
 -
\frac{|\bm P_f|^2}{E_f+M_f}\mathcal F_2^A(q^2)
\Biggr],
\\
\mathcal F_4^A(q^2)
&=
\sqrt{\frac32}\,
\frac{M_f}{\mathcal N|\bm P_f|}
H_A^0\!\left(\tfrac12,\tfrac12\right)
-\mathcal F_1^A(q^2)-\mathcal F_2^A(q^2)
\nonumber\\
&\quad
 -
\frac{E_f}{|\bm P_f|^2}
\Biggl[
\sqrt{\frac32}\,
\frac{M_f}{\mathcal N}\,
H_A^3\!\left(\tfrac12,\tfrac12\right)
 -
E_f\mathcal F_1^A(q^2)
 -
\frac{|\bm P_f|^2}{E_f+M_f}\mathcal F_2^A(q^2)
\Biggr].
\end{align}
\end{widetext}

Comparing the covariant tensor decompositions of the two bases, the unreduced form factors $\mathcal F_i^{V/A}(q^2)$ are related to the Adler basis by
\begin{align}
\mathcal F_1^V(q^2)
&=
-\frac{M_i+M_f}{M}\mathcal C_3^V(q^2)
+\frac{\omega_f}{M^2} \mathcal C_4^V(q^2)
\nonumber \\
&
+\frac{\omega_f+q^2}{M^2}\mathcal C_5^V(q^2)
+\mathcal C_6^V(q^2),
\nonumber \\
\mathcal F_2^V(q^2)
&=
-\mathcal C_3^V(q^2),
\nonumber \\ 
\mathcal F_3^V(q^2)
&=
-
\mathcal C_4^V(q^2)-\mathcal C_5^V(q^2),
\nonumber \\
\mathcal F_4^V(q^2)
&=
-\mathcal C_5^V(q^2),
\label{eq:spinchange_F_Adler_map_13_vector}
\end{align}
for the vector current, and
\begin{align}
\mathcal F_1^A(q^2)
&=
\frac{M_i-M_f}{M}\mathcal C_3^A(q^2)
+\frac{\omega_f}{M^2}\mathcal C_4^A(q^2)+\mathcal C_5^A(q^2),
\nonumber \\
\mathcal F_2^A(q^2)
&=
-\mathcal C_3^A(q^2),
\quad
\mathcal F_3^A(q^2)
=
-\mathcal C_4^A(q^2),
\quad
\mathcal F_4^A(q^2)
=
\mathcal C_6^A(q^2),
\label{eq:spinchange_F_Adler_map_13_axial}
\end{align}
for the axial-vector current.
For the vector current, imposing CVC ($\mathcal C_6^V=0$)~\cite{Lalakulich:2005cs,Hernandez:2007qq} leads to the relation
\begin{equation}
\mathcal F_1^V(q^2)
-\frac{M_i+M_f}{M}\mathcal F_2^V(q^2)
+\frac{\omega_f}{M^2}\mathcal F_3^V(q^2)
+\frac{q^2}{M^2}\mathcal F_4^V(q^2)=0 ,
\label{eq:spinchange_F_CVC_13}
\end{equation}
which allows $\mathcal F_1^V(q^2)$ to be expressed in terms of $\mathcal F_2^V(q^2)$, $\mathcal F_3^V(q^2)$, and $\mathcal F_4^V(q^2)$, leaving three independent vector form factors in the CVC limit.
For the axial-vector current, the relation $\mathcal F_4^A(q^2)=\mathcal C_6^A(q^2)$ shows that the pseudoscalar pole is carried solely by the longitudinal form factor $\mathcal F_4^A(q^2)$, while $\mathcal F_1^A(q^2)$, $\mathcal F_2^A(q^2)$, and $\mathcal F_3^A(q^2)$ remain regular throughout the physical decay region.

\subsection{Decay observables}

Substituting the hadronic matrix element $H^\nu$ in Eq.~\eqref{eq:master_integral} into the transition amplitude in Eq.~\eqref{eq:Amplitude}, the differential decay width after averaging over the initial baryon spin and summing over the final state polarizations is given by
\begin{align}
	d\Gamma
	&=
	\frac{(2\pi)^4}{2M_i}\,
	\frac{1}{2J_i+1}
	\sum_{\lambda_i,\lambda_f,s_\ell,s_\nu}
	|\mathcal{M}_\pm|^2\,
	\delta^{(4)}(P_i-P_f-p_\ell-p_\nu)
	\nonumber\\
	&\quad\times
	\frac{d^3\bm{P}_f}{(2\pi)^3\,2E_f}
	\frac{d^3\bm{p}_\ell}{(2\pi)^3\,2E_\ell}
	\frac{d^3\bm{p}_\nu}{(2\pi)^3\,2E_\nu},
	\label{eq:differential_width}
\end{align}
where $J_i$ is the spin of the initial baryon.
Integrating Eq.~\eqref{eq:differential_width} over the physical three-body phase space yields the partial decay width $\Gamma_\ell$.
The corresponding branching fraction is then obtained as $\mathcal{B}_\ell = \Gamma_\ell \tau_{B_i}$, with the initial baryon lifetime $\tau_{B_i}$ taken from the RPP~\cite{ParticleDataGroup:2024cfk}.

In addition to the integrated decay rate and branching fraction, the lepton angular distribution provides further insight into the weak transition dynamics.
Retaining the momentum transfer $q^2$ and the charged lepton polar angle $\theta_\ell$ in Eq.~\eqref{eq:differential_width} yields the double differential decay width $d^2\Gamma/(dq^2\,d\cos\theta_\ell)$.
Here, $\theta_\ell$ is the polar angle of the charged lepton in the dilepton rest frame, measured relative to the virtual $W^\pm$ momentum $\bm q=-\bm P_f$ in the initial baryon rest frame (opposite to the final baryon momentum).
In this angular distribution, the parity-violating interference between the transverse vector and axial-vector currents produces a lepton helicity-nonflip term odd in $\cos\theta_\ell$.
For a finite charged lepton mass, the lepton helicity-flip transition introduces an additional $\cos\theta_\ell$-odd contribution from the interference between the timelike and longitudinal amplitudes, proportional to $m_\ell^2/q^2$~\cite{Korner:1989qb,Gutsche:2015mxa,Huang:2021ots}.
Taking the difference between the forward ($\cos\theta_\ell>0$) and backward ($\cos\theta_\ell<0$) hemispheres isolates this odd component and defines the lepton forward--backward asymmetry:
\begin{equation}
A_{FB}^{\ell}(q^2)
=
\frac{
\displaystyle \left(\int_0^1-\int_{-1}^0\right)
d\cos\theta_\ell\,
\dfrac{d^2\Gamma}{dq^2\,d\cos\theta_\ell}
}{
\displaystyle \left(\int_0^1+\int_{-1}^0\right)
d\cos\theta_\ell\,
\dfrac{d^2\Gamma}{dq^2\,d\cos\theta_\ell}
}.
\label{eq:afb_12to32_charm}
\end{equation}
A positive (negative) $A_{FB}^{\ell}(q^2)$ corresponds to preferential emission of the charged lepton along (opposite to) the $\bm q$ direction in the dilepton rest frame.

Complementary to the lepton angular asymmetry, the polarization of the daughter baryon provides another sensitive probe of the weak current structure.
Leaving the final baryon helicity unsummed in Eq.~\eqref{eq:differential_width} and integrating over the charged lepton angle yields the helicity-dependent decay rates of the final baryon, from which one determines its longitudinal polarization asymmetry $\alpha_{B_f}(q^2)$.
This observable characterizes the net preference between the positive- and negative-helicity states of the emitted baryon along its momentum direction.
For the spin-$3/2$ final baryon in $\Omega_c^0\to\Omega^-$, $\uparrow$ and $\downarrow$ denote the combined positive ($\lambda_f=+1/2,+3/2$) and negative ($\lambda_f=-1/2,-3/2$) helicity states, respectively, while for $\Omega^-\to\Xi^0$ they reduce to the single helicity states $\lambda_f=\pm1/2$.
The polarization asymmetry is defined as
\begin{equation}
\alpha_{B_f}(q^2)=
\frac{d\Gamma_\uparrow/dq^2-d\Gamma_\downarrow/dq^2}
{d\Gamma_\uparrow/dq^2+d\Gamma_\downarrow/dq^2}.
\label{eq:alpha_baryon_12to32_charm}
\end{equation}
Pure vector or pure axial-vector interactions populate the positive- and negative-helicity states with equal probability. 
In contrast, their parity-violating interference creates an asymmetry between $d\Gamma_\uparrow/dq^2$ and $d\Gamma_\downarrow/dq^2$.
Unlike the decay rate $d\Gamma_\ell/dq^2$, $\alpha_{B_f}(q^2)$ is therefore directly sensitive to the relative sign between the vector and axial-vector helicity amplitudes.
Finally, the integrated asymmetries $\langle A_{FB}\rangle$ and $\langle\alpha_{B_f}\rangle$ are obtained by integrating the numerators and denominators of Eqs.~\eqref{eq:afb_12to32_charm} and~\eqref{eq:alpha_baryon_12to32_charm} separately over the physical $q^2$ region~\cite{Gutsche:2015mxa}.

\subsection{Parameters and conventions}

The baryon spatial wave functions, configuration mixing coefficients, and constituent quark masses in Eq.~\eqref{eq:master_integral} are taken directly from our previous baryon mass spectrum calculation~\cite{Ni:2026arb}, with $m_{u/d}=368.5\,\mathrm{MeV}$, $m_s=460.7\,\mathrm{MeV}$, and $m_c=1550.8\,\mathrm{MeV}$.
The remaining physical inputs, including the baryon masses and lifetimes, the lepton and pseudoscalar meson masses, the Fermi constant $G_F$, and the CKM matrix elements $V_{us}$ and $V_{cs}$, are taken from the RPP~\cite{ParticleDataGroup:2024cfk}.
For the covariant form factor decompositions, we consistently use the momentum transfer $q^\mu=P_i^\mu-P_f^\mu$ and set the reference mass scale to $M=M_i$ in both the Adler basis ($\mathcal C_i^{V,A}$) and the unreduced basis ($\mathcal F_i^{V,A}$).

With these inputs and conventions fixed, no additional adjustable parameters are introduced in the weak transition calculation.
At each $q^2$, the hadronic helicity amplitudes are obtained by summing Eq.~\eqref{eq:master_integral} over the baryon configurations; they directly determine the transition form factors via the algebraic inversion relations and yield the decay observables via phase space integration.

\section{Results and discussion}
\label{sec:results}

\begin{figure}[!t]
\centering
\includegraphics[width=0.88\columnwidth]{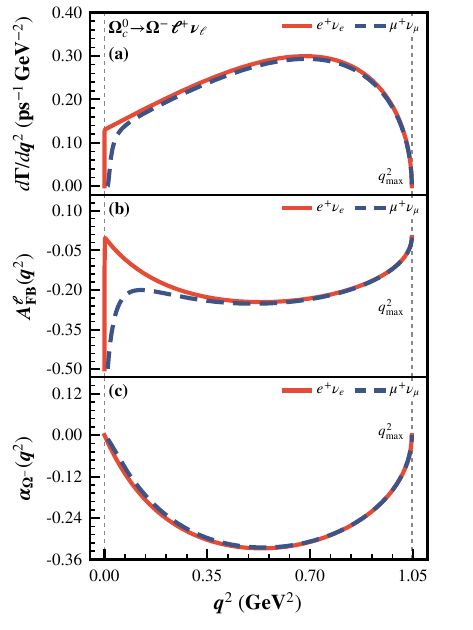}
\caption{
  The $q^2$ dependence of the differential decay width and angular observables
  for $\Omega_c^0\to\Omega^-\ell^+\nu_\ell$. Panels (a) and (b) show
  $d\Gamma/dq^2$ and $A_{FB}^{\ell}(q^2)$ for the electron mode (red solid
  curves) and the muon mode (blue dashed curves). Panel (c) shows the
  corresponding final-$\Omega^-$ polarization asymmetry
  $\alpha_{\Omega^-}(q^2)$ for the two lepton modes.
}
\label{fig:Omegac_to_Omega_observables_q2}
\end{figure}

The calculated decay observables and transition form factors at $q^2=0$ for $\Omega_c^0\to\Omega^-\ell^+\nu_\ell$ and $\Omega^-\to\Xi^0\ell^-\bar\nu_\ell$ are summarized in Tables~\ref{tab:decay_observables} and~\ref{tab:form_factors_q2}, respectively.
The corresponding differential decay spectra and angular observables are displayed in Figs.~\ref{fig:Omegac_to_Omega_observables_q2} and~\ref{fig:Omega_to_Xi0_observables_q2}, with the form factor $q^2$ shapes collected in Appendix~\ref{app:form_factor_q2}.

\begin{table*}[t]
	\centering
	\caption{%
		Partial decay widths $\Gamma$, branching fractions $\mathcal B$, lepton flavor universality ratios $R_{\mu e}\equiv\Gamma_\mu/\Gamma_e$,
		lepton forward--backward asymmetries $\langle A_{FB}\rangle$, and final baryon longitudinal
		polarization asymmetries $\langle\alpha_{B_f}\rangle$ for the spin-changing semileptonic decays
		$\Omega_c^0\to\Omega^-\ell^+\nu_\ell$ and $\Omega^-\to\Xi^0\ell^-\bar\nu_\ell$.
		The theoretical branching fractions are calculated or rescaled using the RPP lifetimes
		$\tau_{\Omega_c^0}=273\,\mathrm{fs}$ and $\tau_{\Omega^-}=82.1\,\mathrm{ps}$~\cite{ParticleDataGroup:2024cfk}.
		The widths not directly given in the original references are converted from the corresponding branching fractions.
	}
	\label{tab:decay_observables}
	\small
	\setlength{\tabcolsep}{0pt}
	\renewcommand{\arraystretch}{1.05}
	\begin{tabular*}{0.996\textwidth}{@{}l@{\extracolsep{\fill}}ccccccccc@{}}
		\toprule\toprule
		\multirow{2}{*}{Method} & \multicolumn{2}{c}{$\Gamma$} & \multicolumn{2}{c}{$\mathcal{B}$} & \multirow{2}{*}{$R_{\mu e}$} & \multicolumn{2}{c}{$\langle A_{FB}\rangle$} & \multicolumn{2}{c}{$\langle \alpha_{B_f}\rangle$} \\
		\cmidrule(lr){2-3} \cmidrule(lr){4-5} \cmidrule(lr){7-8} \cmidrule(lr){9-10}
		& $\ell=e$ & $\ell=\mu$ & $\ell=e$ & $\ell=\mu$ & & $\ell=e$ & $\ell=\mu$ & $\ell=e$ & $\ell=\mu$ \\
		\midrule
		\multicolumn{10}{l}{$\Omega_c^0\to\Omega^-\ell^+\nu_\ell$ ($\Gamma$ in units of $10^{10}\,\mathrm{s}^{-1}$; $\mathcal B$ in units of $10^{-2}$)} \\
		CQM~\cite{Pervin:2006ie} & $47.4/53.9$ & --- & $12.9/14.7$ & --- & --- & --- & --- & --- & --- \\
		LFQM~\cite{Hsiao:2020gtc} & $2.015(75)$ & $1.866(75)$ & $0.550(20)$ & $0.509(20)$ & $0.926$ & --- & --- & --- & --- \\
		LFQM~\cite{Huang:2021ots} & $1.993(78)$ & $1.925(78)$ & $0.544(21)$ & $0.526(21)$ & $0.966$ & $-0.244(3)$ & $-0.273(5)$ & --- & --- \\
		LCSR~\cite{Aliev:2022gxi} & $7.69$ & $7.31$ & $2.10$ & $2.00$ & $0.951$ & --- & --- & --- & --- \\
		CQM~\cite{Zeng:2024yiv} & $15.15(179)$ & $14.22(164)$ & $4.14(49)$ & $3.88(45)$ & $0.938$ & --- & --- & --- & --- \\
		QCDSR~\cite{Shi:2025ocl} & $6.79(459)$ & $6.53(444)$ & $1.85(125)$ & $1.78(121)$ & $0.962$ & --- & --- & --- & --- \\
		LFQM~\cite{Zhang:2025pde} & $22.03(486)$ & --- & $6.03(134)$ & --- & --- & --- & --- & --- & --- \\
		This work & $24.761$ & $23.706$ & $6.760$ & $6.472$ & $0.957$ & $-0.199$ & $-0.220$ & $-0.266$ & $-0.266$ \\
		\midrule
		\multicolumn{10}{l}{$\Omega^-\to\Xi^0\ell^-\bar\nu_\ell$ ($\Gamma$ in units of $10^{7}\,\mathrm{s}^{-1}$; $\mathcal B$ in units of $10^{-3}$)} \\
		SU(3)~\cite{Finjord:1979pz} & $10.6/12.9$ & --- & $8.7/10.6$ & --- & --- & --- & --- & --- & --- \\
		SU(3)~\cite{Wang:2019alu} & $6.82(341)$ & $4.51(219)$ & RPP input & $3.7(18)$ & $0.661$ & --- & --- & --- & --- \\
		B$\chi$PT~\cite{Holmberg:2019ltw,Mommers:2022dgw} & $6.82(341)$ & $4.62$ & RPP input & $3.79$ & $0.677$ & --- & --- & --- & --- \\
		RPP~\cite{ParticleDataGroup:2024cfk} & --- & --- & $5.6(28)$ & --- & --- & --- & --- & --- & --- \\
		This work & $4.588$ & $3.064$ & $3.766$ & $2.515$ & $0.668$ & $+0.132$ & $+0.038$ & $+0.088$ & $+0.089$ \\
		\bottomrule\bottomrule
	\end{tabular*}
\end{table*}

\subsection{$\Omega_c^0 \to \Omega^- \ell^+ \nu_\ell$}
\label{sec:Omegac_to_Omega_discussion}

The absolute branching fractions of $\Omega_c^0\to\Omega^-\ell^+\nu_\ell$ have not yet been directly measured, and the available experimental data are reported relative to the reference mode $\Omega_c^0\to\Omega^-\pi^+$~\cite{ParticleDataGroup:2024cfk}.
For the electron mode, the CLEO Collaboration first measured the inverse ratio $\mathcal B(\Omega^-\pi^+)/\mathcal B(\Omega^-e^+\nu_e)=0.41\pm0.19\pm0.04$~\cite{CLEO:2002imi}, while the Belle and ALICE Collaborations subsequently obtained $\mathcal B(\Omega^-e^+\nu_e)/\mathcal B(\Omega^-\pi^+)=1.98\pm0.13\pm0.08$~\cite{Belle:2021dgc} and $1.12\pm0.22\pm0.27$~\cite{ALICE:2024xjt}, respectively.
To test lepton flavor universality, the Belle Collaboration also measured the muon mode $\mathcal B(\Omega^-\mu^+\nu_\mu)/\mathcal B(\Omega^-\pi^+)=1.94\pm0.18\pm0.10$; in the ratio between the electron and muon modes, the reference branching fraction $\mathcal B(\Omega^-\pi^+)$ cancels out, yielding $\mathcal B_e/\mathcal B_\mu=1.02\pm0.10\pm0.02$ ($R_{\mu e}=0.980\pm0.098$)~\cite{Belle:2021dgc}.

In the following, we first compare our predictions of $\mathcal B_{e/\mu}$ and $R_{\mu e}$ with the experimental data.
Then, we examine the differential decay widths $d\Gamma/dq^2$, the lepton forward--backward asymmetries $A_{FB}^{\ell}(q^2)$, and the final $\Omega^-$ longitudinal polarization asymmetry $\alpha_{\Omega^-}(q^2)$ shown in Fig.~\ref{fig:Omegac_to_Omega_observables_q2}.
Finally, we list the transition form factors at maximum recoil in both the unreduced and Adler bases, and use the spin selection rules of the ground state baryon to explain the absence of longitudinal vector components, as well as the more than 50\% reduction of the leading axial-vector coupling relative to the static $\mathrm{SU}(6)$ limit.

Our calculated branching fractions are $\mathcal B_e=6.76\%$ and $\mathcal B_\mu=6.47\%$, with the electron mode consistent with the three-quark LFQM prediction $\mathcal B_e=(6.03\pm1.34)\%$~\cite{Zhang:2025pde}.
However, other theoretical approaches in the literature exhibit a sizeable dispersion: an earlier CQM calculation gave $\mathcal B_\ell=(12.9\text{--}14.7)\%$~\cite{Pervin:2006ie}, while QCDSR~\cite{Shi:2025ocl}, LCSR~\cite{Aliev:2022gxi}, and the quark-diquark LFQM~\cite{Hsiao:2020gtc} yielded $\mathcal B_\ell=(0.51\text{--}2.10)\%$.
By contrast, the predicted lepton flavor ratios in Table~\ref{tab:decay_observables} lie in the much narrower range $R_{\mu e}\simeq0.926\text{--}0.966$.
Because both decay modes share the same hadronic transition under lepton flavor universality, the model-dependent hadronic matrix elements largely cancel in the ratio, leaving $R_{\mu e}$ governed mainly by kinematic muon-mass effects.
Our predicted value $R_{\mu e}=0.957$ ($\mathcal B_e/\mathcal B_\mu=1.045$) is in good agreement with the Belle Collaboration measurement~\cite{Belle:2021dgc}.

As shown in Fig.~\ref{fig:Omegac_to_Omega_observables_q2}(a), the $d\Gamma/dq^2$ distributions of both lepton modes peak near $q^2\simeq0.68\,\mathrm{GeV}^2$.
Because of the small electron mass, the electron decay rate rises steeply just above threshold, and a similar behavior also appears in the differential asymmetry $A_{FB}^e(q^2)$ shown in Fig.~\ref{fig:Omegac_to_Omega_observables_q2}(b).
With the forward axis chosen along the virtual $W^+$ momentum, $A_{FB}^\ell(q^2)$ remains negative over the entire physical region, giving the integrated asymmetries $\langle A_{FB}\rangle_e=-0.199$ and $\langle A_{FB}\rangle_\mu=-0.220$.
The more negative asymmetry in the muon mode arises from the helicity-flip terms proportional to $m_\mu^2/q^2$.
These results are consistent with the LFQM angular distributions in Ref.~\cite{Huang:2021ots}, whose coefficients give $\langle A_{FB}\rangle_e=-0.244(3)$ and $\langle A_{FB}\rangle_\mu=-0.273(5)$ after reversing the forward axis to the convention used here, as listed in Table~\ref{tab:decay_observables}.

Unlike the forward--backward asymmetry, the final $\Omega^-$ longitudinal polarization asymmetry $\alpha_{\Omega^-}(q^2)$ in Fig.~\ref{fig:Omegac_to_Omega_observables_q2}(c) is largely insensitive to the lepton mass, yielding nearly equal integrated values $\langle\alpha_{\Omega^-}\rangle_e\simeq\langle\alpha_{\Omega^-}\rangle_\mu\simeq-0.266$.
The negative sign of $\langle\alpha_{\Omega^-}\rangle$ shows that the decay preferentially populates the negative helicity states ($\lambda_f=-1/2,-3/2$).
With increasing $q^2$, $\alpha_{\Omega^-}(q^2)$ reaches a minimum of $\sim-0.33$ near $q^2\simeq0.54\,\mathrm{GeV}^2$, and then approaches zero at the zero recoil point ($q^2=q^2_{\max}$, $|\bm P_f|\to0$).
In the $1/2^+\to3/2^+$ transition, the leading spatial vector current is a $P$ wave suppressed by $|\bm P_f|$, while the axial-vector current proceeds via an $S$ wave.
As $|\bm P_f|\to0$, all vector helicity amplitudes vanish~\cite{Huang:2021ots}, which removes the $V-A$ interference responsible for $\alpha_{\Omega^-}(q^2)$ and drives it to zero.

The transition form factors at maximum recoil ($q^2=0$) are summarized in Table~\ref{tab:form_factors_q2}.
For $\Omega_c^0\to\Omega^-$, we compare our results in the unreduced $\mathcal F_i^{V,A}$ basis with previous LFQM and LCSR calculations.
Our leading transverse form factors, $\mathcal F_1^V(0)=2.368$ and $\mathcal F_1^A(0)=-1.196$, agree closely with the three-quark LFQM values $2.622$ and $-1.084$~\cite{Zhang:2025pde}, while the quark-diquark LFQM~\cite{Hsiao:2020gtc} and LCSR~\cite{Aliev:2022gxi} calculations give smaller magnitudes.
As shown in Eqs.~\eqref{eq:spinchange_F1V_12to32} and~\eqref{eq:spinchange_F1A_12to32}, these two form factors are directly related to the $|\lambda_f|=3/2$ transverse helicity amplitudes $H_V^1(\tfrac32,\tfrac12)$ and $H_A^1(\tfrac32,\tfrac12)$.
Their opposite signs, $\mathcal F_1^V(0)>0$ and $\mathcal F_1^A(0)<0$, give $H_V^1(\tfrac32,\tfrac12)>0$ and $H_A^1(\tfrac32,\tfrac12)>0$, resulting in destructive $V-A$ interference for $(\lambda_f,\lambda_i)=(+\tfrac32,+\tfrac12)$ and constructive interference for $(-\tfrac32,-\tfrac12)$, which leads to $d\Gamma_\downarrow > d\Gamma_\uparrow$ in accordance with the negative polarization asymmetry $\langle\alpha_{\Omega^-}\rangle$ obtained above.

The remaining form factors are largely governed by the underlying spin structure of the model.
Because the ground state baryons are described by $L=0$ configurations with an inert spin-$1$ $ss$ spectator core, the transverse amplitudes satisfy the fixed recoupling ratio $H_{V/A}^1(\tfrac32,\tfrac12)=\sqrt3\,H_{V/A}^1(\tfrac12,-\tfrac12)$ across the whole $q^2$ region.
For the vector current, both the temporal and longitudinal components vanish, $H_V^0=H_V^3=0$, due to the spin selection rules of the ground state baryons together with parity conservation.
Consequently, the unreduced vector form factors are determined entirely by $\mathcal F_1^V(q^2)$, giving $\mathcal F_2^V(q^2)=[M_f/(E_f+M_f)]\mathcal F_1^V(q^2)$, $\mathcal F_3^V(q^2)=-[M_i/(E_f+M_f)]\mathcal F_1^V(q^2)$, and $\mathcal F_4^V(q^2)=0$.
At $q^2=0$, these relations yield $\mathcal F_2^V(0)=1.119$ and $\mathcal F_3^V(0)=-1.804$, in good agreement with the LFQM results $1.283$ and $-1.811$~\cite{Zhang:2025pde}.
In the Adler basis, this corresponds to $\mathcal C_5^V(q^2)=\mathcal C_6^V(q^2)=0$ and $\mathcal C_4^V(q^2)=-(M_i/M_f)\mathcal C_3^V(q^2)$, consistent with the relations obtained in the CQM calculation of doubly heavy baryon semileptonic decays~\cite{Albertus:2012jt}.

For the axial-vector current, the dominant transition strength near $q^2\to0$ is governed by the effective coupling $\mathcal C_5^A(q^2)$, which is related to the unreduced form factors through $\mathcal C_5^A = \mathcal F_1^A+[(M_i-M_f)/M]\mathcal F_2^A+(\omega_f/M^2)\mathcal F_3^A$.
Our dynamical calculation yields $\mathcal C_5^A(0)=-0.874$, close to the combination $-0.915$ formed by the LFQM form factors of Ref.~\cite{Zhang:2025pde}, consistent with the close agreement of the two predicted widths.
Compared with the static $\mathrm{SU}(6)$ baseline $\mathcal C_5^{A,\text{stat.}}=-2$ (Appendix~\ref{app:static_spin_flavor_factors}), this coupling is reduced by more than $50\%$ due to spatial wave function mismatch and relativistic recoil.
Finally, the longitudinal structure $\mathcal F_4^A = \mathcal C_6^A$ is reconstructed via the $D_s$ pole prescription in Eq.~\eqref{eq:spinchange_C6A_pole_12to32_charm}, yielding $\mathcal F_4^A(0)=-1.638$.
Because the pole position $m_{D_s}^2\simeq 3.87\,\mathrm{GeV}^2$ lies far above the physical boundary $q^2_{\max}\simeq 1.05\,\mathrm{GeV}^2$, this term varies smoothly across the physical region and has negligible impact on the decay observables.

As a whole, for the $\Omega_c^0\to\Omega^-\ell^+\nu_\ell$ decay, our predicted ratio $R_{\mu e}\simeq0.957$ agrees well with the Belle Collaboration measurement.
For the differential observables, the dominance of negative-helicity transitions under $V-A$ interference keeps both $A_{FB}^\ell(q^2)$ and $\alpha_{\Omega^-}(q^2)$ negative across the physical region, while the $P$-wave suppression of the spatial vector current drives $\alpha_{\Omega^-}(q^2)$ to zero at the zero recoil point.
For the transition form factors, the ground state spin selection rules restrict the vector current to purely transverse components, while relativistic recoil and spatial wave function mismatch reduce the leading axial-vector coupling $\mathcal C_5^A(0)$ by more than $50\%$ relative to the static $\mathrm{SU}(6)$ limit.

\begin{figure}[!t]
\centering
\includegraphics[width=0.88\columnwidth]{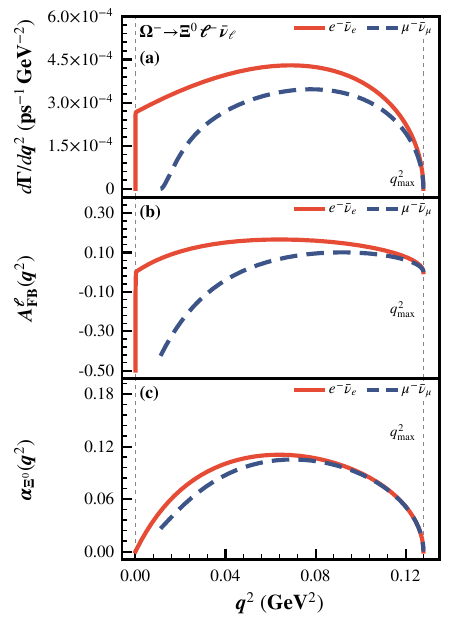}
\caption{
  The $q^2$ dependence of the differential decay width and angular observables for $\Omega^-\to\Xi^0\ell^-\bar\nu_\ell$. 
  Panels (a) and (b) show $d\Gamma/dq^2$ and $A_{FB}^{\ell}(q^2)$ for the electron mode (red solid curves) and the muon mode (blue dashed curves). 
  Panel (c) shows the corresponding final-$\Xi^0$ longitudinal polarization asymmetry $\alpha_{\Xi^0}(q^2)$ for the two lepton modes. 
}
\label{fig:Omega_to_Xi0_observables_q2}
\end{figure}

\begin{table*}[!t]
	\centering
	\caption{%
		Transition form factors at $q^2=0$ in the Adler basis ($\mathcal C_i^{V,A}$) and the unreduced basis ($\mathcal F_i^{V,A}$) for $\Omega_c^0\to\Omega^-$ and $\Omega^-\to\Xi^0$ decay. 
		For comparison, the results from other theoretical studies are listed in the unreduced basis for $\Omega_c^0\to\Omega^-$ and in the Adler basis for $\Omega^-\to\Xi^0$.
		Our results for both transitions are given in both bases.
		The two bases are related by Eqs.~\eqref{eq:spinchange_F_Adler_map_13_vector}, \eqref{eq:spinchange_F_Adler_map_13_axial}, and~\eqref{eq:spinchange_F_Adler_map_31}.
	}
	\label{tab:form_factors_q2}
	\setlength{\tabcolsep}{0pt}
	\renewcommand{\arraystretch}{1.3}
	\begin{tabular*}{0.996\textwidth}{@{}l@{\extracolsep{\fill}}cccccccc@{}}
		\toprule\toprule
		Method & $\mathcal C_3^V(0)$ & $\mathcal C_4^V(0)$ & $\mathcal C_5^V(0)$ & $\mathcal C_6^V(0)$ & $\mathcal C_3^A(0)$ & $\mathcal C_4^A(0)$ & $\mathcal C_5^A(0)$ & $\mathcal C_6^A(0)$ \\
		\midrule
		\multicolumn{9}{l}{$\Omega_c^0\to\Omega^-\ell^+\nu_\ell$} \\
		This work & $-1.119$ & $1.804$  & $0.000$ & $0.000$ & $0.000$ & $-1.046$ & $-0.874$ & $-1.638$ \\
		\multicolumn{9}{l}{$\Omega^-\to\Xi^0\ell^-\bar\nu_\ell$} \\
		SU(3)~\cite{Finjord:1979pz} & $-6.325(123)$ & $0.000$ & $0.000$ & $0.000$ & $0.000$ & $0.000$ & $2.078$ & --- \\
		$\chi$SM~\cite{Yang:2015era} & ---               & ---               & ---              & ---              & ---              & ---               & $1.612(7)$        & --- \\
		$\chi$QSM~\cite{Suh:2022guw} & ---               & ---               & ---              & ---              & ---              & ---               & $1.30$    & --- \\
		This work & $-2.225$ & $-2.225$ & $0.000$ & $0.000$ & $0.000$ & $-0.547$ & $1.477$  & $16.953$ \\
		\midrule\midrule
		Method & $\mathcal F_1^V(0)$ & $\mathcal F_2^V(0)$ & $\mathcal F_3^V(0)$ & $\mathcal F_4^V(0)$ & $\mathcal F_1^A(0)$ & $\mathcal F_2^A(0)$ & $\mathcal F_3^A(0)$ & $\mathcal F_4^A(0)$ \\
		\midrule
		\multicolumn{9}{l}{$\Omega_c^0\to\Omega^-\ell^+\nu_\ell$} \\
		LFQM~\cite{Hsiao:2020gtc} & $0.970$ & $0.540$ & $0.882$ & $0.350$ & $-0.440$ & $2.050$ & $-2.187$ & $-0.060$ \\
		LCSR~\cite{Aliev:2022gxi} & $0.160$ & $-0.550$ & $0.932$ & $-0.680$ & $-0.160$ & $-0.480$ & $-0.932$ & $0.680$ \\
		LFQM~\cite{Zhang:2025pde} & $2.622$ & $1.283$ & $-1.811$ & $-0.164$ & $-1.084$ & $2.198$ & $-2.163$ & $-0.032$ \\
		This work & $2.368$ & $1.119$  & $-1.804$ & $0.000$ & $-1.196$ & $0.000$ & $1.046$  & $-1.638$ \\
		\multicolumn{9}{l}{$\Omega^-\to\Xi^0\ell^-\bar\nu_\ell$} \\
		This work & $3.549$ & $-2.225$ & $-2.225$ & $0.000$ & $1.373$  & $0.000$ & $-0.547$ & $-16.953$ \\
		\bottomrule\bottomrule
	\end{tabular*}
\end{table*}

\subsection{$\Omega^- \to \Xi^0 \ell^- \bar{\nu}_\ell$}
\label{sec:Omega_decay_discussion}

Compared with $\Omega_c^0\to\Omega^-\ell^+\nu_\ell$, the hyperon decay $\Omega^-\to\Xi^0\ell^-\bar\nu_\ell$ has a much narrower phase space because $M_{\Omega^-}-M_{\Xi^0}\simeq358\,\mathrm{MeV}$, giving $q^2_{\max}\simeq0.128\,\mathrm{GeV}^2$.
For the muon mode ($q^2_{\min}=m_\mu^2$), the ratio $m_\mu^2/q^2_{\max}\simeq0.087$ is nearly an order of magnitude larger than the value $0.011$ in $\Omega_c^0\to\Omega^-\mu^+\nu_\mu$, leading to a much stronger phase space suppression.
Experimentally, only the electron mode has been measured, with $\mathcal B_e^{\mathrm{exp}}=(5.6\pm2.8)\times10^{-3}$~\cite{BRISTOL-GENEVA-HEIDELBERG-ORSAY-RUTHERFORD-STRASBOURG:1984jku,ParticleDataGroup:2024cfk}, while the muon mode $\Omega^-\to\Xi^0\mu^-\bar\nu_\mu$ remains unobserved.
In this work, both modes are calculated directly from the baryon wave functions, giving $\mathcal B_e=3.77\times10^{-3}$, $\mathcal B_\mu=2.52\times10^{-3}$, and $R_{\mu e}=0.668$.
For the electron mode, our predicted $\mathcal B_e$ lies within the experimental uncertainty and is smaller than the early $\mathrm{SU}(3)$ estimates of $(4.6\text{--}5.5)\times10^{-3}$~\cite{Slaughter:1995ix} and $(8.7\text{--}10.6)\times10^{-3}$~\cite{Finjord:1979pz}.
For the muon mode, the $\mathrm{SU}(3)$~\cite{Wang:2019alu} and B$\chi$PT~\cite{Holmberg:2019ltw,Mommers:2022dgw} studies fit their unknown coupling parameters to $\mathcal B_e^{\mathrm{exp}}$ and thus predict larger values $\mathcal B_\mu\simeq(3.7\text{--}3.8)\times10^{-3}$.
However, because these coupling parameters cancel in the ratio, the lepton flavor ratios predicted across all approaches lie in a narrow range $R_{\mu e}\simeq0.66\text{--}0.68$, showing that the reduction of the muon rate is governed mainly by phase space suppression.

The differential decay widths $d\Gamma/dq^2$, lepton forward--backward asymmetries $A_{FB}^{\ell}(q^2)$, and final $\Xi^0$ longitudinal polarization asymmetries $\alpha_{\Xi^0}(q^2)$ for $\Omega^-\to\Xi^0\ell^-\bar\nu_\ell$ are displayed in Figs.~\ref{fig:Omega_to_Xi0_observables_q2}(a)--\ref{fig:Omega_to_Xi0_observables_q2}(c), respectively.
From Fig.~\ref{fig:Omega_to_Xi0_observables_q2}(a), one can see that the electron decay spectrum peaks near $q^2\simeq0.069\,\mathrm{GeV}^2$, while the muon spectrum peaks higher near $q^2\simeq0.078\,\mathrm{GeV}^2$.
In Fig.~\ref{fig:Omega_to_Xi0_observables_q2}(b), the electron asymmetry $A_{FB}^e(q^2)$ is governed by the positive transverse $V-A$ interference and stays positive over almost the entire physical region, giving $\langle A_{FB}\rangle_e=+0.132$.
For the muon mode, the negative helicity-flip contribution ($\propto m_\mu^2/q^2$) dominates near the threshold $q^2=m_\mu^2$ and drives $A_{FB}^\mu(q^2)<0$; as $q^2$ increases, this contribution falls off rapidly, so $A_{FB}^\mu(q^2)$ crosses zero at $q^2\simeq0.047\,\mathrm{GeV}^2$ and turns positive at larger $q^2$, yielding a much smaller integrated value $\langle A_{FB}\rangle_\mu=+0.038$.
In Fig.~\ref{fig:Omega_to_Xi0_observables_q2}(c), the longitudinal polarization asymmetry $\alpha_{\Xi^0}(q^2)$ is largely insensitive to the lepton mass, giving $\langle\alpha_{\Xi^0}\rangle_e=+0.088$ and $\langle\alpha_{\Xi^0}\rangle_\mu=+0.089$.
Although the muon curve lies slightly below the electron curve at low $q^2$, the electron mode retains a large decay rate down to $q^2\simeq m_e^2$ [Fig.~\ref{fig:Omega_to_Xi0_observables_q2}(a)] where $\alpha_{\Xi^0}(q^2)\to0$, which enlarges the total width in the denominator and slightly dilutes $\langle\alpha_{\Xi^0}\rangle_e$ relative to $\langle\alpha_{\Xi^0}\rangle_\mu$.
While the left-handed weak transition ($\lambda_f=\lambda_i-1$) suppresses positive final helicities in the $1/2^+\to3/2^+$ charm decay, the reversed $3/2^+\to1/2^+$ spin recoupling favors $\lambda_f=+1/2$ over $\lambda_f=-1/2$, keeping $\alpha_{\Xi^0}(q^2)$ positive throughout the physical region.
With increasing $q^2$, $\alpha_{\Xi^0}(q^2)$ reaches a broad maximum near $q^2\simeq0.065\,\mathrm{GeV}^2$ and vanishes at the zero recoil point ($q^2=q^2_{\max}$) due to the $P$-wave suppression of the spatial vector current, as in $\Omega_c^0\to\Omega^-\ell^+\nu_\ell$.

For the $\Omega^-\to\Xi^0$ transition form factors at maximum recoil ($q^2=0$) in Table~\ref{tab:form_factors_q2}, CVC and the ground state spin selection rules again give $\mathcal C_5^V(0)=\mathcal C_6^V(0)=\mathcal F_4^V(0)=0$ and $\mathcal C_3^V(0)=\mathcal C_4^V(0)=-2.225$, which correspond to the leading transverse vector form factor $\mathcal F_1^V(0)=3.549$.
For the axial-vector current, our leading coupling $\mathcal C_5^A(0)=1.477$ is reduced by about $26\%$ from the static $\mathrm{SU}(6)$ limit $\mathcal C_5^{A,\text{stat.}}=+2$ due to relativistic recoil, and lies between the $\chi$SM result $1.612\pm0.007$~\cite{Yang:2015era} and the $\chi$QSM prediction $1.30$~\cite{Suh:2022guw}.
Together with $\mathcal C_3^A(0)=0$, the negative recoil term $\mathcal C_4^A(0)=-0.547$ reduces the transverse axial-vector form factor by about $7\%$, giving $\mathcal F_1^A(0)=1.373$.
Finally, the longitudinal form factor $\mathcal C_6^A(0)=-\mathcal F_4^A(0)=16.953$ is strongly enhanced by the nearby kaon pole ($m_K^2\simeq0.244\,\mathrm{GeV}^2$), although its contribution to the decay width remains suppressed by $m_\ell^2$.

Overall, compared with $\Omega_c^0\to\Omega^-\ell^+\nu_\ell$, the narrower phase space of $\Omega^-\to\Xi^0\ell^-\bar\nu_\ell$ enhances the muon mass effects, reducing $R_{\mu e}$ to $0.668$ and driving $A_{FB}^\mu(q^2)$ negative near threshold.
For the angular and polarization observables, the reversed $3/2^+\to 1/2^+$ spin transition turns both $A_{FB}^e(q^2)$ and $\alpha_{\Xi^0}(q^2)$ positive across the physical region, while $P$-wave suppression of the spatial vector current still drives $\alpha_{\Xi^0}(q^2)$ to zero at zero recoil.
For the transition form factors, the small energy release preserves a large spatial wave function overlap, limiting the reduction of $\mathcal C_5^A(0)$ from the static $\mathrm{SU}(6)$ limit to about $26\%$.

\section{Summary}
\label{sec:summary}

In this work, we have investigated the spin-changing semileptonic decays $\Omega_c^0\to\Omega^-\ell^+\nu_\ell$ ($1/2^+\to 3/2^+$) and $\Omega^-\to\Xi^0\ell^-\bar\nu_\ell$ ($3/2^+\to 1/2^+$) within the relativistic three-quark model.
Both decays share a spin-1 $ss$ spectator pair, and their transition amplitudes are calculated using baryon wave functions determined from the mass spectrum, with relativistic recoil and Wigner rotations included.

The main results and physical conclusions are summarized as follows:

(i) The predicted electron branching fraction for $\Omega^-\to\Xi^0\ell^-\bar\nu_\ell$ and lepton flavor ratio $R_{\mu e}$ for $\Omega_c^0\to\Omega^-\ell^+\nu_\ell$ are consistent with the experimental data.
Since hadronic uncertainties largely cancel in $R_{\mu e}$, its decrease from $0.96$ in $\Omega_c^0\to\Omega^-$ to $0.67$ in $\Omega^-\to\Xi^0$ mainly reflects the stronger phase space suppression from the muon mass.

(ii) The final baryon longitudinal polarizations take opposite signs, with $\langle\alpha_{\Omega^-}\rangle\simeq -0.27$ and $\langle\alpha_{\Xi^0}\rangle\simeq +0.09$.
Because the left-handed weak current lowers the baryon helicity by one unit, it suppresses positive final helicities in the $1/2^+\to 3/2^+$ decay but favors $\lambda_f=+1/2$ in the $3/2^+\to 1/2^+$ decay.

(iii) The ground state spin selection rules restrict the vector transition current to purely transverse components governed by $\mathcal F_1^V$ ($\mathcal C_{3,4}^V$).
For the axial-vector current, relativistic recoil and wave function mismatch reduce the leading coupling $\mathcal C_5^A(0)$ from the static $\mathrm{SU}(6)$ limit by more than $50\%$ in $\Omega_c^0\to\Omega^-$, but by only about $26\%$ in $\Omega^-\to\Xi^0$ due to its smaller energy release.

Future experimental measurements of the branching fractions, lepton flavor ratios, and angular distributions, together with lattice QCD calculations of the form factors, can test these predictions and clarify the dynamics of spin-changing baryon transitions.

\begin{acknowledgments}
This work is supported by the National Natural Science Foundation of China (Grant Nos. 12547111, 12221005 and 12688101), the Chinese Academy of Sciences under Grant No. YSBR-101, and the National Key Research and Development Program of China under Contract No. 2025YFA1613900.
The authors used ChatGPT (Astra), Gemini 4 Neon, and Claude Opus 5.5 for language editing and assistance with numerical code and the development and checking of analytical derivations. 
The authors directed the use of these tools, reviewed and verified all outputs, and take full responsibility for the content of the manuscript.
\end{acknowledgments}

\section*{Data Availability}
All data supporting the findings of this article are available within the article.

\appendix

\section{Configuration wave functions}
\label{app:configuration_wave_functions}

In this appendix, we summarize the spatial, spin, and flavor wave functions of the configuration basis states for $\Xi^0$, $\Omega^-$, and $\Omega_c^0$ in Eq.~\eqref{eq:spinchange_cfg_states}.
Because the color singlet $\chi_c=\frac{1}{\sqrt6}\epsilon_{abc}|q^a q^b q^c\rangle$ is totally antisymmetric, Fermi statistics requires the combined spatial, spin, and flavor wave function to be totally symmetric under the permutation group $S_3$, and this common color factor is omitted below.

In the constituent quark model, the internal relative motion of the three quarks is described by the Jacobi momenta
\begin{equation}
\bm k_\rho = \frac{\bm k_1-\bm k_2}{\sqrt2}, \qquad
\bm k_\lambda = \frac{\bm k_1+\bm k_2-2\bm k_3}{\sqrt6}.
\end{equation}
For each mode $\zeta\in\{\rho,\lambda\}$, the single-mode harmonic oscillator wave function in momentum space takes the form $\psi_{nlm}(\bm k_\zeta)=\mathcal R_{nl}(k_\zeta;\alpha_\zeta) Y_{lm}(\hat{\bm k}_\zeta)$, with the radial wave function
\begin{align}
\mathcal R_{nl}(k_\zeta;\alpha_\zeta)
&=
\frac{(-1)^n (-i)^l}{\alpha_\zeta^{3/2}}
\sqrt{\frac{2n!}{\Gamma(n+l+3/2)}}
\left(\frac{k_\zeta}{\alpha_\zeta}\right)^l
\nonumber\\
&\quad\times e^{-k_\zeta^2/(2\alpha_\zeta^2)}
L_n^{l+1/2}\!\left(\frac{k_\zeta^2}{\alpha_\zeta^2}\right),
\label{eq:spinchange_cfg_radial}
\end{align}
where $\alpha_\zeta$ is the oscillator width parameter and $L_n^{l+1/2}$ is the associated Laguerre polynomial.
Coupling the two Jacobi modes to total orbital angular momentum $L$ with projection $M_L$, the spatial basis states are given by
\begin{align}
&\Psi_{N_{\mathrm{osc}}LM_L}^{(n_\rho l_\rho,n_\lambda l_\lambda)}
(\bm k_\rho,\bm k_\lambda)
\nonumber\\
&=\sum_{m_\rho,m_\lambda}
\langle l_\rho m_\rho\,l_\lambda m_\lambda|LM_L\rangle
\psi_{n_\rho l_\rho m_\rho}(\bm k_\rho)
\psi_{n_\lambda l_\lambda m_\lambda}(\bm k_\lambda),
\label{eq:spinchange_cfg_spatial}
\end{align}
where $N_{\mathrm{osc}} = 2n_\rho + l_\rho + 2n_\lambda + l_\lambda$ denotes the total harmonic oscillator shell number.
For the ground state baryons studied in this work, the spatial basis is truncated at $N_{\mathrm{osc}}\le2$ with $L=0$~\cite{Ni:2026arb}, including the ground state $(n_\rho l_\rho,n_\lambda l_\lambda)=(00,00)$, the two radial excitations $(10,00)$ and $(00,10)$, and the orbital excitation $(01,01)$.

For the light baryons $\Xi^0$ and $\Omega^-$, these spatial states are combined into basis functions with definite $S_3$ permutation symmetries,
\begin{align}
\Psi_{000}^{S}&=\Psi_{000}^{(00,00)},\nonumber\\
\Psi_{200}^{S}&=\frac{1}{\sqrt2}\left(\Psi_{200}^{(10,00)}+\Psi_{200}^{(00,10)}\right),\nonumber\\
\Psi_{200}^{\rho}&=-\Psi_{200}^{(01,01)},\nonumber\\
\Psi_{200}^{\lambda}&=\frac{1}{\sqrt2}\left(-\Psi_{200}^{(10,00)}+\Psi_{200}^{(00,10)}\right),
\label{eq:spinchange_cfg_spatial_combinations}
\end{align}
where the superscript $S$ denotes the totally symmetric state, while $\rho$ and $\lambda$ denote the mixed-symmetry states that are antisymmetric and symmetric under spectator exchange ($1\leftrightarrow 2$), respectively.
Following Ref.~\cite{Ni:2026bjs}, we take the state with the active quark in slot 3 and the spectator pair in slots $(12)$ as the reference configuration $[3]$, while the configurations in slots $[j]$ ($j=1,2$) are obtained through the permutations $\widehat P_{j3}$.
For the singly charmed baryon $\Omega_c^0$, with the charm quark in the reference slot $[3]$, the four spatial wave functions are denoted by $\Psi_1^{[3]}=\Psi_{000}^{(00,00)}$, $\Psi_2^{[3]}=\Psi_{200}^{(10,00)}$, $\Psi_3^{[3]}=\Psi_{200}^{(00,10)}$, and $\Psi_4^{[3]}=\Psi_{200}^{(01,01)}$, with $\Psi_\kappa^{[j]}=\widehat P_{j3}\Psi_\kappa^{[3]}$ ($j=1,2$).

Coupling three quark spins via $1/2\otimes1/2\otimes1/2 = 1/2 \oplus 1/2 \oplus 3/2$ yields two mixed-symmetry doublets ($\rho$ and $\lambda$) and a totally symmetric quadruplet ($S$).
In the spin-$1/2$ sector, with the active quark in slot $[3]$ and the spectator pair coupled to $S_{12}=0$ ($\rho$) or $S_{12}=1$ ($\lambda$), the spin wave functions $\chi_{1/2}^{\zeta,[3]}(\lambda)$ ($\lambda=\pm1/2$) are explicitly given by~\cite{Isgur:1978xj}
\begin{align}
\chi_{1/2}^{\rho,[3]}\!\left(\frac12\right) &= \frac{1}{\sqrt2}\left(\ket{\uparrow\downarrow\uparrow}-\ket{\downarrow\uparrow\uparrow}\right), \nonumber \\
\chi_{1/2}^{\rho,[3]}\!\left(-\frac12\right) &= \frac{1}{\sqrt2}\left(\ket{\uparrow\downarrow\downarrow}-\ket{\downarrow\uparrow\downarrow}\right), \nonumber\\
\chi_{1/2}^{\lambda,[3]}\!\left(\frac12\right) &= \frac{1}{\sqrt6}\left(2\ket{\uparrow\uparrow\downarrow}-\ket{\uparrow\downarrow\uparrow}-\ket{\downarrow\uparrow\uparrow}\right), \nonumber \\
\chi_{1/2}^{\lambda,[3]}\!\left(-\frac12\right) &= \frac{1}{\sqrt6}\left(\ket{\uparrow\downarrow\downarrow}+\ket{\downarrow\uparrow\downarrow}-2\ket{\downarrow\downarrow\uparrow}\right),
\label{eq:spin_half_basis}
\end{align}
with $\chi_{1/2}^{\zeta,[j]}=\widehat P_{j3}\chi_{1/2}^{\zeta,[3]}$ for $j=1,2$ ($\zeta=\rho,\lambda$).
For the spin-$3/2$ sector, the spin quadruplet $\chi_{3/2}^S(\lambda)$ is totally symmetric under quark permutations and takes the form
\begin{align}
\chi_{3/2}^{S}\!\left(\frac32\right) &= \ket{\uparrow\uparrow\uparrow}, \nonumber \\
\chi_{3/2}^{S}\!\left(\frac12\right) &= \frac{1}{\sqrt3}\left(\ket{\uparrow\uparrow\downarrow}+\ket{\uparrow\downarrow\uparrow}+\ket{\downarrow\uparrow\uparrow}\right), \nonumber\\
\chi_{3/2}^{S}\!\left(-\frac12\right) &= \frac{1}{\sqrt3}\left(\ket{\downarrow\downarrow\uparrow}+\ket{\downarrow\uparrow\downarrow}+\ket{\uparrow\downarrow\downarrow}\right), \nonumber \\
\chi_{3/2}^{S}\!\left(-\frac32\right) &= \ket{\downarrow\downarrow\downarrow}.
\label{eq:spin_threehalf_basis}
\end{align}

For the octet $\Xi^0(uss)$ in the reference slot $[3]$, the flavor wave functions are
\begin{align}
\phi_\Xi^{\rho,[3]}&=\frac{|uss\rangle-|sus\rangle}{\sqrt2},\nonumber\\
\phi_\Xi^{\lambda,[3]}&=\frac{|uss\rangle+|sus\rangle-2|ssu\rangle}{\sqrt6},
\label{eq:spinchange_cfg_xi_flavor}
\end{align}
with $\phi_\Xi^{\zeta,[j]}=\widehat P_{j3}\phi_\Xi^{\zeta,[3]}$ for $j=1,2$ ($\zeta=\rho,\lambda$).
Coupling these flavor states with the spin doublets in Eq.~\eqref{eq:spin_half_basis} yields the $\mathrm{SU}(6)$ symmetric $\mathbf{56}$-plet and mixed-symmetry $\mathbf{70}$-plet spin--flavor wave functions,
\begin{align}
\Phi_{\mathbf{56},\Xi}^{S} &= \frac{1}{\sqrt2}\left(\phi_\Xi^{\rho,[3]}\chi_{1/2}^{\rho,[3]}+\phi_\Xi^{\lambda,[3]}\chi_{1/2}^{\lambda,[3]}\right), \nonumber\\
\Phi_{\mathbf{70},\Xi}^{\rho,[3]} &= \frac{1}{\sqrt2}\left(\phi_\Xi^{\rho,[3]}\chi_{1/2}^{\lambda,[3]}+\phi_\Xi^{\lambda,[3]}\chi_{1/2}^{\rho,[3]}\right), \nonumber\\
\Phi_{\mathbf{70},\Xi}^{\lambda,[3]} &= \frac{1}{\sqrt2}\left(\phi_\Xi^{\rho,[3]}\chi_{1/2}^{\rho,[3]}-\phi_\Xi^{\lambda,[3]}\chi_{1/2}^{\lambda,[3]}\right).
\label{eq:spinchange_cfg_xi_sf}
\end{align}
Combining Eq.~\eqref{eq:spinchange_cfg_xi_sf} with the spatial basis in Eq.~\eqref{eq:spinchange_cfg_spatial_combinations} gives the three configuration basis states for $\Xi^0$,
\begin{align}
|B_{\Xi,1}\rangle &= \Psi_{000}^{S}\Phi_{\mathbf{56},\Xi}^{S}, \nonumber\\
|B_{\Xi,2}\rangle &= \Psi_{200}^{S}\Phi_{\mathbf{56},\Xi}^{S}, \nonumber\\
|B_{\Xi,3}\rangle &= \frac{1}{\sqrt2}\left(\Psi_{200}^{\rho}\Phi_{\mathbf{70},\Xi}^{\rho,[3]}+\Psi_{200}^{\lambda}\Phi_{\mathbf{70},\Xi}^{\lambda,[3]}\right).
\label{eq:spinchange_cfg_xi}
\end{align}

For the decuplet $\Omega^-(sss)$, both the flavor state $\phi_\Omega^S=|sss\rangle$ and the spin quadruplet $\chi_{3/2}^S$ in Eq.~\eqref{eq:spin_threehalf_basis} are totally symmetric under $S_3$.
Consequently, only the symmetric spatial components $\Psi_{000}^{S}$ and $\Psi_{200}^{S}$ are allowed, yielding
\begin{align}
|B_{\Omega,1}\rangle &=\Psi_{000}^{S}\phi_\Omega^S\chi_{3/2}^S,\nonumber\\
|B_{\Omega,2}\rangle &=\Psi_{200}^{S}\phi_\Omega^S\chi_{3/2}^S.
\label{eq:spinchange_cfg_omega}
\end{align}

For the sextet $\Omega_c^0(css)$, we take the charm quark in slot $[3]$ as the reference configuration ($\phi_{\Omega_c}^{\lambda,[3]}=|ssc\rangle$).
Since the identical $ss$ spectator pair is flavor-symmetric, the spatial and spin wave functions must have the same symmetry under $1\leftrightarrow 2$: the $S$-wave spectator modes ($\kappa=1,2,3$ with $l_\rho=0$) pair with $\chi_{1/2}^{\lambda,[3]}$ ($S_{ss}=1$), while the internal $P$-wave mode ($\kappa=4$ with $l_\rho=1$) pairs with $\chi_{1/2}^{\rho,[3]}$ ($S_{ss}=0$).
Summing over the three charm slots with $\phi_{\Omega_c}^{\lambda,[1]}=|css\rangle$ and $\phi_{\Omega_c}^{\lambda,[2]}=|scs\rangle$ gives the physical configurations~\cite{Perez-Marcial:1989sch}
\begin{align}
|B_{\Omega_c,\kappa}\rangle &=\frac{1}{\sqrt3}\Bigl[\Psi_\kappa^{[1]}|css\rangle\chi_{1/2}^{\lambda,[1]}+\Psi_\kappa^{[2]}|scs\rangle\chi_{1/2}^{\lambda,[2]}\nonumber\\
&\quad+\Psi_\kappa^{[3]}|ssc\rangle\chi_{1/2}^{\lambda,[3]}\Bigr],\quad\kappa=1,2,3,\nonumber\\
|B_{\Omega_c,4}\rangle &=\frac{1}{\sqrt3}\Bigl[\Psi_4^{[1]}|css\rangle\chi_{1/2}^{\rho,[1]}+\Psi_4^{[2]}|scs\rangle\chi_{1/2}^{\rho,[2]}\nonumber\\
&\quad+\Psi_4^{[3]}|ssc\rangle\chi_{1/2}^{\rho,[3]}\Bigr].
\label{eq:spinchange_cfg_omegac}
\end{align}

\section{Transition matrix elements}
\label{app:transition_matrices}

To evaluate the transition kernel $\left[\mathcal G_{\kappa_f\kappa_i}^{fi}(j)\right]_{s's}(\lambda_f,\lambda_i)$ in Eq.~\eqref{eq:spin_flavor_operator}, we define the single-line flavor overlaps and spin transition blocks as
\begin{align}
I_{\zeta_f\zeta_i}^{fi,j}
&\equiv
\left\langle\phi_f^{\zeta_f,[j]}\right|\hat F_j^{q_fq_i}\left|\phi_i^{\zeta_i,[j]}\right\rangle,
\nonumber\\
\left[\mathcal S_j^{\zeta_f\zeta_i}(\lambda_f,\lambda_i)\right]_{s's}
&\equiv
\left\langle\chi_{J_f}^{\zeta_f,[j]}(\lambda_f)\right|\hat S_j^{s's}\left|\chi_{J_i}^{\zeta_i,[j]}(\lambda_i)\right\rangle,
\label{eq:slot_spin_blocks_def}
\end{align}
where $\zeta_f$ and $\zeta_i$ denote the permutation symmetry ($S$, $\rho$, or $\lambda$) of the final and initial states.
In what follows, the slot label $[j]$ is omitted for the totally symmetric states $\phi_\Omega^S$ and $\chi_{3/2}^S$, and the helicity arguments $(\lambda_f,\lambda_i)$ are suppressed.
Because the spin-triplet spectator pair ($S_{ss}=1$) in $\chi_{3/2}^{S}$ is orthogonal to the spin-singlet pair ($S_{ss}=0$) in $\chi_{1/2}^{\rho,[j]}$, the $\rho$-type spin blocks vanish,
\begin{equation}
\left[\mathcal S_j^{S\rho}\right]_{s's} = \left[\mathcal S_j^{\rho S}\right]_{s's} = 0,
\label{eq:SroS}
\end{equation}
leaving only $[\mathcal S_j^{S\lambda}]_{s's}$ and $[\mathcal S_j^{\lambda S}]_{s's}$.
Likewise, spectator flavor symmetry yields $I_{S\lambda}^{\Omega\Omega_c,j} = 1$ for $\Omega_c^0\to\Omega^-$, $I_{\lambda S}^{\Xi\Omega,j} = -\sqrt{2/3}$ for $\Omega^-\to\Xi^0$, and $I_{\rho S}^{\Xi\Omega,j} = 0$.

For $\Omega_c^0\to\Omega^-$, in the basis of final $\Omega^-$ states ($\kappa_f=1,2$) and initial $\Omega_c^0$ configurations ($\kappa_i=1,2,3,4$), the $2\times4$ transition kernel on the reference active line $j=3$ is given by
\begin{widetext}
\begin{align}
\big[\mathcal G_{\kappa_f\kappa_i}^{\Omega\Omega_c}(3)\big]_{s's}
&=
\frac{I_{S\lambda}^{\Omega\Omega_c,3}}{\sqrt3}
\begin{pmatrix}
\Psi_{000}^{S,(f)*} \Psi_1^{[3],(i)} \left[\mathcal S_3^{S\lambda}\right]_{s's}
&
\Psi_{000}^{S,(f)*} \Psi_2^{[3],(i)} \left[\mathcal S_3^{S\lambda}\right]_{s's}
&
\Psi_{000}^{S,(f)*} \Psi_3^{[3],(i)} \left[\mathcal S_3^{S\lambda}\right]_{s's}
&
0
\\[3.5pt]
\Psi_{200}^{S,(f)*} \Psi_1^{[3],(i)} \left[\mathcal S_3^{S\lambda}\right]_{s's}
&
\Psi_{200}^{S,(f)*} \Psi_2^{[3],(i)} \left[\mathcal S_3^{S\lambda}\right]_{s's}
&
\Psi_{200}^{S,(f)*} \Psi_3^{[3],(i)} \left[\mathcal S_3^{S\lambda}\right]_{s's}
&
0
\end{pmatrix}_{\kappa_f\kappa_i}.
\label{eq:spinchange_cfg_kernel_charm}
\end{align}
\end{widetext}
Here, the superscripts $(i)$ and $(f)$ indicate that the spatial wave functions carry the oscillator parameters of the initial and final baryons and are evaluated at the Jacobi momenta $(\bm k_\rho,\bm k_\lambda)$ and $(\bm k'_\rho,\bm k'_\lambda)$, respectively.
The factor $1/\sqrt3$ comes from the slot symmetrization of $|B_{\Omega_c,\kappa_i}\rangle$ in Eq.~\eqref{eq:spinchange_cfg_omegac}, and the fourth column ($\kappa_i=4$) vanishes by Eq.~\eqref{eq:SroS}.
For active quark lines $j=1,2$, permuting the charm quark to slot $j$ replaces $\Psi_{\kappa_i}^{[3],(i)}$ by $\Psi_{\kappa_i}^{[j],(i)}$, while $[\mathcal S_j^{S\lambda}]_{s's}=[\mathcal S_3^{S\lambda}]_{s's}$ and the symmetric $\Omega^-$ spatial wave functions remain unchanged.

For $\Omega^-\to\Xi^0$, in the basis of final $\Xi^0$ configurations ($\kappa_f=1,2,3$) and initial $\Omega^-$ states ($\kappa_i=1,2$), the $3\times2$ transition kernel on the reference line $j=3$ is given by
\begin{widetext}
\begin{align}
\big[\mathcal G_{\kappa_f\kappa_i}^{\Xi\Omega}(3)\big]_{s's}
&=
\frac{I_{\lambda S}^{\Xi\Omega,3}}{\sqrt2}
\begin{pmatrix}
\Psi_{000}^{S,(f)*} \Psi_{000}^{S,(i)} \left[\mathcal S_3^{\lambda S}\right]_{s's}
&
\Psi_{000}^{S,(f)*} \Psi_{200}^{S,(i)} \left[\mathcal S_3^{\lambda S}\right]_{s's}
\\[3.5pt]
\Psi_{200}^{S,(f)*} \Psi_{000}^{S,(i)} \left[\mathcal S_3^{\lambda S}\right]_{s's}
&
\Psi_{200}^{S,(f)*} \Psi_{200}^{S,(i)} \left[\mathcal S_3^{\lambda S}\right]_{s's}
\\[3.5pt]
-\dfrac{\Psi_{200}^{\lambda,(f)*} \Psi_{000}^{S,(i)} \left[\mathcal S_3^{\lambda S}\right]_{s's}}{\sqrt2}
&
-\dfrac{\Psi_{200}^{\lambda,(f)*} \Psi_{200}^{S,(i)} \left[\mathcal S_3^{\lambda S}\right]_{s's}}{\sqrt2}
\end{pmatrix}_{\kappa_f\kappa_i}.
\label{eq:spinchange_cfg_kernel_light}
\end{align}
\end{widetext}
Here, the prefactor $1/\sqrt2$ arises from the $\mathbf{56}$-plet spin--flavor state $\Phi_{\mathbf{56},\Xi}^S$ in Eq.~\eqref{eq:spinchange_cfg_xi_sf} ($\kappa_f=1,2$).
In the third row ($\kappa_f=3$), $I_{\rho S}^{\Xi\Omega,3}=0$ and $[\mathcal S_3^{\rho S}]_{s's}=0$ together eliminate the $\Psi_{200}^{\rho,(f)*}$ mode, while the factor $-1/\sqrt2$ multiplying $\Psi_{200}^{\lambda,(f)*}$ follows from $\Phi_{\mathbf{70},\Xi}^{\lambda,[3]}$ and $|B_{\Xi,3}\rangle$ in Eqs.~\eqref{eq:spinchange_cfg_xi_sf}--\eqref{eq:spinchange_cfg_xi}.
On active lines $j=1,2$, the first two rows preserve their spatial forms because $\Psi_{000}^S$ and $\Psi_{200}^S$ are invariant under permutations (with $[\mathcal S_j^{\lambda S}]_{s's}=[\mathcal S_3^{\lambda S}]_{s's}$). In contrast, the third-row spatial factor $-\Psi_{200}^{\lambda,(f)*}/\sqrt2$ transforms under the Jacobi coordinate permutations $\widehat P_{13}$ and $\widehat P_{23}$ into $(\pm\sqrt3\,\Psi_{200}^{\rho,(f)*}+\Psi_{200}^{\lambda,(f)*})/(2\sqrt2)$, respectively~\cite{Bijker:1994yr,Salom:2017ekb}.

\section{$\Omega^-\to\Xi^0$ Form factor projection}
\label{sec:spinchange_ff_31_light}

For the spin-parity $3/2^+\to 1/2^+$ decay $\Omega^-\to\Xi^0\ell^-\bar\nu_\ell$, the initial spin-$3/2$ hyperon is described by the Rarita--Schwinger vector--spinor $u_\alpha(P_i,\lambda_i)$ defined in Eq.~\eqref{eq:spinchange_rs_expansion_31}.
Setting the reference mass to $M=M_i=M_\Omega$, the hadronic vector and axial-vector currents in the Adler parameterization are given by
\begin{widetext}
\begin{align}
	H_V^\nu(\lambda_f,\lambda_i;P_i,P_f)
	&=
	\bar u(P_f,\lambda_f)
	\Bigg[
	\frac{\mathcal C_3^V(q^2)}{M}
	\left(g^{\alpha\nu}\slashed q-q^\alpha\gamma^\nu\right)
	+
	\frac{\mathcal C_4^V(q^2)}{M^2}
	\left(g^{\alpha\nu}\,q\!\cdot\!P_i-q^\alpha P_i^\nu\right)
	\nonumber\\
	&+\frac{\mathcal C_5^V(q^2)}{M^2}
	\left(g^{\alpha\nu}\,q\!\cdot\!P_f-q^\alpha P_f^\nu\right)
	+
	\mathcal C_6^V(q^2)g^{\alpha\nu}
	\Bigg]
	\gamma^5 u_\alpha(P_i,\lambda_i),
	\label{eq:spinchange_vector_current}
\end{align}
\begin{align}
	H_A^\nu(\lambda_f,\lambda_i;P_i,P_f)
	&=
	\bar u(P_f,\lambda_f)
	\Bigg[
	\frac{\mathcal C_3^A(q^2)}{M}
	\left(g^{\alpha\nu}\slashed q-q^\alpha\gamma^\nu\right)
	+
	\frac{\mathcal C_4^A(q^2)}{M^2}
	\left(g^{\alpha\nu}\,q\!\cdot\!P_i-q^\alpha P_i^\nu\right)
	\nonumber\\
	&+
	\mathcal C_5^A(q^2)g^{\alpha\nu}
	+
	\frac{\mathcal C_6^A(q^2)}{M^2}q^\alpha q^\nu
	\Bigg]
	u_\alpha(P_i,\lambda_i).
	\label{eq:spinchange_axial_current}
\end{align}
\end{widetext}
Computing the currents with the kinematics and helicity spinors in Eqs.~\eqref{eq:spinchange_omega_def} and~\eqref{eq:spinchange_projection_kinematics}, the four independent helicity amplitudes take the explicit forms
\begin{widetext}
\begin{align}
	H_V^1\!\left(\tfrac12,\tfrac32\right)
	&=
	-\frac{\mathcal N R}{\sqrt2}
	\Biggl[
	\frac{M_i+M_f}{M}\mathcal C_3^V(q^2)
	-
	\frac{\omega_i}{M^2}\mathcal C_4^V(q^2)
	-
	\frac{\omega_f}{M^2}\mathcal C_5^V(q^2)
	-
	\mathcal C_6^V(q^2)
	\Biggr],
	\\
	H_V^1\!\left(\tfrac12,-\tfrac12\right)
	&=
	\frac{\mathcal N R}{\sqrt6}
	\Biggl[
	\frac{M_i+M_f}{M}\mathcal C_3^V(q^2)
	-
	\frac{\omega_i}{M^2}\mathcal C_4^V(q^2)
	-
	\frac{\omega_f}{M^2}\mathcal C_5^V(q^2)
	-
	\mathcal C_6^V(q^2)
	\Biggr]
	-
	\sqrt{\frac23}\,
	\frac{\mathcal N |\bm{P}_f|}{M}\,\mathcal C_3^V(q^2),
	\\
	H_V^0\!\left(\tfrac12,\tfrac12\right)
	&=
	\sqrt{\frac23}\,
	\mathcal N R |\bm{P}_f|
	\Biggl[
	-\frac{\mathcal C_3^V(q^2)}{M}
	+
	\frac{\mathcal C_4^V(q^2)}{M}
	+
	\frac{E_f}{M^2}\mathcal C_5^V(q^2)
	\Biggr],
	\label{eq:spinchange_master_amplitudes}
	\\
	H_V^3\!\left(\tfrac12,\tfrac12\right)
	&=
	-\sqrt{\frac23}\,
	\mathcal N R
	\Biggl[
	\Delta
	\Biggl(
	-\frac{\mathcal C_3^V(q^2)}{M}
	+
	\frac{\mathcal C_4^V(q^2)}{M}
	+
	\frac{E_f}{M^2}\mathcal C_5^V(q^2)
	\Biggr)
	+
	\mathcal C_6^V(q^2)
	\Biggr],
\end{align}
\begin{align}
	H_A^1\!\left(\tfrac12,\tfrac32\right)
	&=
	-\frac{\mathcal N}{\sqrt2}
	\Biggl[
	\frac{M_i-M_f}{M}\mathcal C_3^A(q^2)
	+
	\frac{\omega_i}{M^2}\mathcal C_4^A(q^2)
	+
	\mathcal C_5^A(q^2)
	\Biggr],
	\\
	H_A^1\!\left(\tfrac12,-\tfrac12\right)
	&=
	\frac{\mathcal N}{\sqrt6}
	\Biggl[
	\frac{M_i-M_f}{M}\mathcal C_3^A(q^2)
	+
	\frac{\omega_i}{M^2}\mathcal C_4^A(q^2)
	+
	\mathcal C_5^A(q^2)
	\Biggr]
	-
	\sqrt{\frac23}\,
	\frac{\mathcal N R |\bm{P}_f|}{M}\,\mathcal C_3^A(q^2),
	\\
	H_A^0\!\left(\tfrac12,\tfrac12\right)
	&=
	\sqrt{\frac23}\,
	\mathcal N |\bm{P}_f|
	\Biggl[
	-\frac{\mathcal C_3^A(q^2)}{M}
	-
	\frac{\mathcal C_4^A(q^2)}{M}
	+
	\frac{\Delta}{M^2}\mathcal C_6^A(q^2)
	\Biggr],
	\\
	H_A^3\!\left(\tfrac12,\tfrac12\right)
	&=
	\sqrt{\frac23}\,
	\mathcal N
	\Biggl[
	\frac{\Delta}{M}\mathcal C_3^A(q^2)
	+
	\frac{\Delta}{M}\mathcal C_4^A(q^2)
	+
	\mathcal C_5^A(q^2)
	-
	\frac{|\bm{P}_f|^2}{M^2}\mathcal C_6^A(q^2)
	\Biggr].
\end{align}
\end{widetext}

Inverting these amplitude relations determines the Adler form factors directly from the calculated helicity components:
\begin{widetext}
\begin{align}
	\mathcal C_3^V(q^2)
	&=
	-
	\frac{M}{\sqrt2\,\mathcal N\,|\bm{P}_f|}
	\Biggl[
	\sqrt3\,H_V^1\!\left(\tfrac12,-\tfrac12\right)
	+
	H_V^1\!\left(\tfrac12,\tfrac32\right)
	\Biggr],
	\label{eq:spinchange_C3V}
	\\
	\mathcal C_4^V(q^2)
	&=
	\sqrt{\frac32}\,
	\frac{M}{\mathcal N R|\bm{P}_f|}\,
	H_V^0\!\left(\tfrac12,\tfrac12\right)
	-
	\frac{\sqrt2\,ME_f}{\mathcal N R|\bm{P}_f|^2}\,
	H_V^1\!\left(\tfrac12,\tfrac32\right)
	-
	\sqrt{\frac32}\,
	\frac{ME_f}{\mathcal N R|\bm{P}_f|^2}\,
	H_V^3\!\left(\tfrac12,\tfrac12\right)
	-
	\frac{M_f(E_f+M_f)}{|\bm{P}_f|^2}\,
	\mathcal C_3^V(q^2),
	\label{eq:spinchange_C4V}
	\\
	\mathcal C_5^V(q^2)
	&=
	\frac{M^2}{|\bm{P}_f|^2}
	\Biggl[
	\frac{E_f+M_f}{M}\mathcal C_3^V(q^2)
	+
	\frac{\sqrt2}{\mathcal N R}\,
	H_V^1\!\left(\tfrac12,\tfrac32\right)
	+
	\sqrt{\frac32}\,
	\frac{1}{\mathcal N R}\,
	H_V^3\!\left(\tfrac12,\tfrac12\right)
	\Biggr],
	\label{eq:spinchange_C5V}
	\\
	\mathcal C_6^V(q^2)
	&=
	-\sqrt{\frac32}\,
	\frac{1}{\mathcal N R}\,
	H_V^3\!\left(\tfrac12,\tfrac12\right)
	-
	\sqrt{\frac32}\,
	\frac{\Delta}{\mathcal N R|\bm{P}_f|}\,
	H_V^0\!\left(\tfrac12,\tfrac12\right),
	\label{eq:spinchange_C6V}
\end{align}
\begin{align}
	\mathcal C_3^A(q^2)
	&=
	-
	\frac{M}{\sqrt2\,\mathcal N\,R\,|\bm{P}_f|}
	\Biggl[
	\sqrt3\,H_A^1\!\left(\tfrac12,-\tfrac12\right)
	+
	H_A^1\!\left(\tfrac12,\tfrac32\right)
	\Biggr],
	\label{eq:spinchange_C3A}
	\\
	\mathcal C_4^A(q^2)
	&=
	-
	\frac{M_i+M_f}{E_f+M_f}\,\mathcal C_3^A
	-
	\sqrt{\frac32}\,
	\frac{M}{\mathcal N |\bm{P}_f|}\,
	H_A^0\!\left(\tfrac12,\tfrac12\right)
	-
	\frac{\sqrt2\Delta M}{\mathcal N|\bm{P}_f|^2}\,
	H_A^1\!\left(\tfrac12,\tfrac32\right)
	-
	\sqrt{\frac32}\,
	\frac{\Delta M}{\mathcal N|\bm{P}_f|^2}\,
	H_A^3\!\left(\tfrac12,\tfrac12\right),
	\label{eq:spinchange_C4A}
	\\
	\mathcal C_5^A(q^2)
	&=
	\frac{q^2}{M(E_f+M_f)}\,\mathcal C_3^A
	+
	\sqrt{\frac32}\,
	\frac{\Delta}{\mathcal N |\bm{P}_f|}\,
	H_A^0\!\left(\tfrac12,\tfrac12\right)
	+
	\frac{\sqrt2\,q^2}{\mathcal N |\bm{P}_f|^2}\,
	H_A^1\!\left(\tfrac12,\tfrac32\right)
	+
	\sqrt{\frac32}\,
	\frac{\Delta^2}{\mathcal N |\bm{P}_f|^2}\,
	H_A^3\!\left(\tfrac12,\tfrac12\right),
	\label{eq:spinchange_C5A}
	\\
	\mathcal C_{6,\mathrm{np}}^A(q^2)
	&=
	\frac{M^2}{|\bm{P}_f|^2}
	\Biggl[
	-
	\frac{\sqrt2}{\mathcal N}\,
	H_A^1\!\left(\tfrac12,\tfrac32\right)
	-
	\sqrt{\frac32}\,
	\frac{1}{\mathcal N}\,
	H_A^3\!\left(\tfrac12,\tfrac12\right)
	-
	\frac{E_f-M_f}{M}\mathcal C_3^A(q^2)
	\Biggr].
	\label{eq:spinchange_C6A_np}
\end{align}
\end{widetext}
These expressions apply at nonzero recoil ($|\bm P_f|\ne0$), while their zero recoil values are obtained from the smooth $|\bm P_f|\to0$ limit.

Alternatively, the hadronic matrix elements can be parameterized in the unreduced form factor basis:
\begin{widetext}
\begin{align}
H_V^\nu
&=
\bar u(P_f,\lambda_f)
\Bigg(
g^{\alpha\nu}\mathcal F_1^V
+\gamma^\nu\frac{P_f^\alpha}{M}\mathcal F_2^V
+\frac{P_f^\alpha P_i^\nu}{M^2}\mathcal F_3^V
+\frac{P_f^\alpha q^\nu}{M^2}\mathcal F_4^V
\Bigg)
\gamma^5 u_\alpha(P_i,\lambda_i),
\label{eq:spinchange_F_basis_31_vector}
\end{align}
\begin{align}
H_A^\nu
&=
\bar u(P_f,\lambda_f)
\Bigg(
g^{\alpha\nu}\mathcal F_1^A
+\gamma^\nu\frac{P_f^\alpha}{M}\mathcal F_2^A
+\frac{P_f^\alpha P_i^\nu}{M^2}\mathcal F_3^A
+\frac{P_f^\alpha q^\nu}{M^2}\mathcal F_4^A
\Bigg)
u_\alpha(P_i,\lambda_i).
\label{eq:spinchange_F_basis_31_axial}
\end{align}
Projecting the unreduced vector current onto the same four helicity amplitudes yields the direct inversion relations:
\begin{align}
\mathcal F_1^V(q^2)
&=
\frac{\sqrt2}{\mathcal N R}\,
H_V^1\!\left(\tfrac12,\tfrac32\right),
\\
\mathcal F_2^V(q^2)
&=
-\frac{M}{2(E_f+M_f)\mathcal N R}
\Bigl[
\sqrt2\,H_V^1\!\left(\tfrac12,\tfrac32\right)
+
\sqrt6\,H_V^1\!\left(\tfrac12,-\tfrac12\right)
\Bigr],
\\
\mathcal F_4^V(q^2)
&=
\frac{M^2}{\mathcal N R|\bm P_f|^2}
\Biggl[
-\sqrt{\frac32}\,
H_V^3\!\left(\tfrac12,\tfrac12\right)
-
\frac{1}{\sqrt2}\,
H_V^1\!\left(\tfrac12,\tfrac32\right)
+
\frac{\sqrt6}{2}\,
H_V^1\!\left(\tfrac12,-\tfrac12\right)
\Biggr],
\\
\mathcal F_3^V(q^2)
&=
-\frac{M}{2(E_f+M_f)\mathcal N R}
\Bigl[
\sqrt2\,H_V^1\!\left(\tfrac12,\tfrac32\right)
+
\sqrt6\,H_V^1\!\left(\tfrac12,-\tfrac12\right)
\Bigr]
+\sqrt{\frac32}\,
\frac{\mathcal N}{2|\bm P_f|^2}
H_V^0\!\left(\tfrac12,\tfrac12\right)
\nonumber\\
&\quad
-
\frac{\Delta M}{\mathcal N R|\bm P_f|^2}
\Biggl[
-\sqrt{\frac32}\,
H_V^3\!\left(\tfrac12,\tfrac12\right)
-
\frac{1}{\sqrt2}\,
H_V^1\!\left(\tfrac12,\tfrac32\right)
+
\frac{\sqrt6}{2}\,
H_V^1\!\left(\tfrac12,-\tfrac12\right)
\Biggr].
\end{align}
Similarly, for the axial-vector current, the unreduced form factors are determined by
\begin{align}
\mathcal F_1^A(q^2)
&=
-\frac{\sqrt2}{\mathcal N}\,
H_A^1\!\left(\tfrac12,\tfrac32\right),
\label{eq:spinchange_F1A_32to12}
\\
\mathcal F_2^A(q^2)
&=
-\frac{M(E_f+M_f)}{2\mathcal N|\bm P_f|^2}
\Bigl[
\sqrt2\,H_A^1\!\left(\tfrac12,\tfrac32\right)
+
\sqrt6\,H_A^1\!\left(\tfrac12,-\tfrac12\right)
\Bigr],
\\
\mathcal F_4^A(q^2)
&=
\frac{M^2}{\mathcal N|\bm P_f|^2}
\Biggl[
\sqrt{\frac32}\,
H_A^3\!\left(\tfrac12,\tfrac12\right)
+
\frac{1}{\sqrt2}\,
H_A^1\!\left(\tfrac12,\tfrac32\right)
-
\frac{\sqrt6}{2}\,
H_A^1\!\left(\tfrac12,-\tfrac12\right)
\Biggr],
\\
\mathcal F_3^A(q^2)
&=
\frac{M(E_f+M_f)}{2\mathcal N|\bm P_f|^2}
\Bigl[
\sqrt2\,H_A^1\!\left(\tfrac12,\tfrac32\right)
+
\sqrt6\,H_A^1\!\left(\tfrac12,-\tfrac12\right)
\Bigr]
-\sqrt{\frac32}\,
\frac{M}{\mathcal N|\bm P_f|}
H_A^0\!\left(\tfrac12,\tfrac12\right)
\nonumber\\
&\quad
-
\frac{\Delta M}{\mathcal N|\bm P_f|^2}
\Biggl[
\sqrt{\frac32}\,
H_A^3\!\left(\tfrac12,\tfrac12\right)
+
\frac{1}{\sqrt2}\,
H_A^1\!\left(\tfrac12,\tfrac32\right)
-
\frac{\sqrt6}{2}\,
H_A^1\!\left(\tfrac12,-\tfrac12\right)
\Biggr].
\end{align}
\end{widetext}

Matching the tensor structures of the two parameterizations yields the relations between the Adler and unreduced bases:
\begin{align}
\mathcal C_3^V
&=
\mathcal F_2^V,
\qquad 
\mathcal C_4^V
=
\mathcal F_3^V+\mathcal F_4^V,
\qquad
\mathcal C_5^V
=
-\mathcal F_4^V,
\nonumber \\
\mathcal C_6^V
&=
\mathcal F_1^V
+\frac{M_i+M_f}{M}\mathcal F_2^V
-\frac{\omega_i}{M^2}\mathcal F_3^V
-\frac{q^2}{M^2}\mathcal F_4^V,
\end{align}
\begin{align}
\mathcal C_3^A
&=
\mathcal F_2^A,
\qquad 
\mathcal C_4^A
=
\mathcal F_3^A,
\qquad
\mathcal C_6^A
=
-\mathcal F_4^A,
\nonumber \\
\mathcal C_5^A
&=
\mathcal F_1^A
-\frac{M_i-M_f}{M}\mathcal F_2^A
-\frac{\omega_i}{M^2}\mathcal F_3^A .
\label{eq:spinchange_F_Adler_map_31}
\end{align}

Similar to the $\Omega_c^0\to\Omega^-$ transition, the direct inversion in Eq.~\eqref{eq:spinchange_C6A_np} determines only the non-pole part $\mathcal C_{6,\mathrm{np}}^A(q^2)$ without the intermediate pseudoscalar meson pole.
Taking the divergence of the axial-vector current in Eq.~\eqref{eq:spinchange_axial_current} gives
\begin{align}
	q_\nu H_A^\nu
	=
	\left(
	\mathcal C_5^A(q^2)
	+
	\frac{q^2}{M^2}\mathcal C_6^A(q^2)
	\right)
	\bar u(P_f,\lambda_f)\,q^\alpha u_\alpha(P_i,\lambda_i).
	\label{eq:spinchange_axial_divergence}
\end{align}
Under the PCAC hypothesis, this divergence is dominated by the pseudoscalar kaon pole ($m_{\mathcal P}=m_K$), which relates the longitudinal form factor to $\mathcal C_5^A(q^2)$ via the Goldberger--Treiman relation:
\begin{equation}
	\mathcal C_6^A(q^2)
	\simeq
	\frac{M^2\,\mathcal C_5^A(q^2)}{m_{\mathcal P}^2-q^2}.
	\label{eq:spinchange_C6A_pole}
\end{equation}
Through the relation $\mathcal F_4^A=-\mathcal C_6^A$ in Eq.~\eqref{eq:spinchange_F_Adler_map_31}, this pole prescription contributes solely to the longitudinal component $\mathcal F_4^A(q^2)$, while $\mathcal F_{1,2,3}^A(q^2)$ remain determined directly by the regular quark model helicity amplitudes.

\section{Static spin--flavor factors and form factors}
\label{app:static_spin_flavor_factors}

In the static $\mathrm{SU}(6)$ limit ($|\bm P_f|\to0$ and $\kappa_i=\kappa_f=1$ with identical spatial wave functions), the recoil Jacobian, the spectator overlaps $\mathcal W_r$, and the ground state spatial overlap in Eq.~\eqref{eq:master_integral} all reduce to unity.
Meanwhile, with $D=\mathbf 1$, the single-quark current factor $[\mathcal O^\nu_{W,j}]^{s's}/\sqrt{4e_je'_j}$ reduces at leading nonrelativistic order to the matrix element $\mathcal O^{s's}\equiv\langle s'|\hat O|s\rangle$ of a one-body spin operator $\hat O$.
From the $\kappa_i=\kappa_f=1$ entries of the transition kernels in Eqs.~\eqref{eq:spinchange_cfg_kernel_charm} and~\eqref{eq:spinchange_cfg_kernel_light}, the single-line static matrix element on active line $j$ is then given by
\begin{equation}
h_O^{fi,j}(\lambda_f,\lambda_i)
=
\begin{cases}
\dfrac{1}{\sqrt3}\,\mathcal S_O^{S\lambda}(\lambda_f,\lambda_i), & \Omega_c^0\to\Omega^-, \\[4pt]
-\dfrac{1}{\sqrt3}\,\mathcal S_O^{\lambda S}(\lambda_f,\lambda_i), & \Omega^-\to\Xi^0,
\end{cases}
\label{eq:static_slot_factor}
\end{equation}
where the prefactors follow from $I_{S\lambda}^{\Omega\Omega_c,j}/\sqrt3=1/\sqrt3$ and $I_{\lambda S}^{\Xi\Omega,j}/\sqrt2=-1/\sqrt3$, and $\mathcal S_O^{\zeta_f\zeta_i}(\lambda_f,\lambda_i)\equiv\sum_{s',s}\left[\mathcal S_j^{\zeta_f\zeta_i}(\lambda_f,\lambda_i)\right]_{s's}\mathcal O^{s's}$ is the $j$-independent spin recoupling block.

Using the spin wave functions in Eqs.~\eqref{eq:spin_half_basis} and~\eqref{eq:spin_threehalf_basis}, the blocks $\mathcal S_O^{S\lambda}$ and $\mathcal S_O^{\lambda S}$ in matrix form are explicitly given by
\begin{widetext}
\begin{equation}
\setlength{\arraycolsep}{3pt}
\mathcal S_O^{S\lambda}
=
\begin{pmatrix}
\sqrt{\frac23}\,\mathcal O^{\uparrow\downarrow} & 0
\\[0.15em]
\frac{\sqrt2}{3}(\mathcal O^{\downarrow\downarrow}-\mathcal O^{\uparrow\uparrow})
&
\frac{\sqrt2}{3}\mathcal O^{\uparrow\downarrow}
\\[0.15em]
-\frac{\sqrt2}{3}\mathcal O^{\downarrow\uparrow}
&
\frac{\sqrt2}{3}(\mathcal O^{\downarrow\downarrow}-\mathcal O^{\uparrow\uparrow})
\\[0.15em]
0 & -\sqrt{\frac23}\,\mathcal O^{\downarrow\uparrow}
\end{pmatrix}_{\lambda_f,\lambda_i},
\quad
\mathcal S_O^{\lambda S}
=
\begin{pmatrix}
\sqrt{\frac23}\,\mathcal O^{\downarrow\uparrow}
&
\frac{\sqrt2}{3}(\mathcal O^{\downarrow\downarrow}-\mathcal O^{\uparrow\uparrow})
&
-\frac{\sqrt2}{3}\mathcal O^{\uparrow\downarrow}
& 0
\\[0.15em]
0
&
\frac{\sqrt2}{3}\mathcal O^{\downarrow\uparrow}
&
\frac{\sqrt2}{3}(\mathcal O^{\downarrow\downarrow}-\mathcal O^{\uparrow\uparrow})
&
-\sqrt{\frac23}\,\mathcal O^{\uparrow\downarrow}
\end{pmatrix}_{\lambda_f,\lambda_i},
\label{eq:SlaS_spin_blocks}
\end{equation}
\end{widetext}
where the rows and columns of $\mathcal S_O^{S\lambda}$ correspond to $\lambda_f=\tfrac32,\tfrac12,-\tfrac12,-\tfrac32$ and $\lambda_i=\tfrac12,-\tfrac12$, while those of $\mathcal S_O^{\lambda S}$ correspond to $\lambda_f=\tfrac12,-\tfrac12$ and $\lambda_i=\tfrac32,\tfrac12,-\tfrac12,-\tfrac32$.
The two blocks are related by $\mathcal S_O^{\lambda S} = (\mathcal S_{O^\dagger}^{S\lambda})^\dagger$.

Summing over the three active quark lines $j=1,2,3$ gives the total static matrix element
\begin{equation}
 H_O^{fi,\text{stat.}}(\lambda_f,\lambda_i) = 3\,h_O^{fi,3} = \begin{cases} \sqrt3\,\mathcal S_O^{S\lambda}(\lambda_f,\lambda_i), & \Omega_c^0\to\Omega^-, \\[2pt] -\sqrt3\,\mathcal S_O^{\lambda S}(\lambda_f,\lambda_i), & \Omega^-\to\Xi^0, \end{cases} \label{eq:static_total_matrix_element}
\end{equation}
where the three lines contribute equally ($h_O^{fi,1}=h_O^{fi,2}=h_O^{fi,3}$), so the single-line factors $\pm 1/\sqrt3$ in Eq.~\eqref{eq:static_slot_factor} add coherently to yield the prefactors $\pm\sqrt3$.
The single-line and total static matrix elements $h_O^{fi,j}$ and $H_O^{fi,\text{stat.}}$ in Eqs.~\eqref{eq:static_slot_factor} and~\eqref{eq:static_total_matrix_element} are listed in Table~\ref{tab:slot_spinchange_sf}.

\begin{table}[!t]
	\centering
	\caption{Static spin--flavor factors and $\mathrm{SU}(6)$ coefficients for ground state transitions ($\kappa_i=\kappa_f=1$), with $h_O^{fi,j}$ and $H_O^{fi,\text{stat.}}$ defined in Eqs.~\eqref{eq:static_slot_factor} and~\eqref{eq:static_total_matrix_element}. }
	\label{tab:slot_spinchange_sf}
	\setlength{\tabcolsep}{0pt}
	\renewcommand{\arraystretch}{1.05}
	\begin{tabular*}{\columnwidth}{@{\extracolsep{\fill}}cccccc@{}}
		\toprule\toprule
		Channel & Transition & $h_O^{fi,j}$ ($j=1,2,3$) & $H_O^{fi,\text{stat.}}$ & $\mathcal C_5^{A,\text{stat.}}$ & $\mathcal F_1^{A,\text{stat.}}$ \\
		\midrule
		$\Omega_c^0\to\Omega^-\ell^+\nu_\ell$ & $c\to s$ & $\dfrac{1}{\sqrt3}\mathcal S_O^{S\lambda}$ & $\sqrt3\,\mathcal S_O^{S\lambda}$ & $-2$ & $-2$ \\
		\addlinespace[2pt]
		$\Omega^-\to\Xi^0\ell^-\bar\nu_\ell$ & $s\to u$ & $-\dfrac{1}{\sqrt3}\mathcal S_O^{\lambda S}$ & $-\sqrt3\,\mathcal S_O^{\lambda S}$ & $+2$ & $+2$ \\
		\bottomrule\bottomrule
	\end{tabular*}
\end{table}

For the vector current, the time component reduces to the identity operator $\hat O=\mathbf 1$ in the static limit, while the spatial components vanish.
Since $\mathcal O^{s's}=\delta_{s's}$ for $\hat O=\mathbf 1$, both spin blocks in Eq.~\eqref{eq:SlaS_spin_blocks} vanish, $\mathcal S_{\mathbf 1}^{S\lambda}=\mathcal S_{\mathbf 1}^{\lambda S}=\mathbf0$, which gives $H_V^{\nu,\text{stat.}}=0$.
For the axial-vector current, the time component vanishes in the static limit, while the spatial components reduce to the Pauli spin operators $\hat O=\sigma^\nu$.
Taking the transverse component $\nu=1$ ($\hat O=\sigma^1$), we obtain $\mathcal S_{\sigma^1}^{S\lambda}(\tfrac32,\tfrac12) = \mathcal S_{\sigma^1}^{\lambda S}(\tfrac12,\tfrac32) = \sqrt{2/3}$ from Eq.~\eqref{eq:SlaS_spin_blocks}, which gives $H_A^{1,\text{stat.}}(\tfrac32,\tfrac12) = +\sqrt2$ for $\Omega_c^0\to\Omega^-$ and $H_A^{1,\text{stat.}}(\tfrac12,\tfrac32) = -\sqrt2$ for $\Omega^-\to\Xi^0$ via Eq.~\eqref{eq:static_total_matrix_element}.

In the unreduced basis, the form factor $\mathcal F_1^A$ is given by $\mathcal F_1^A=-\sqrt2\,H_A^1(\tfrac32,\tfrac12)/\mathcal N$ for $\Omega_c^0\to\Omega^-$ in Eq.~\eqref{eq:spinchange_F1A_12to32} and $\mathcal F_1^A=-\sqrt2\,H_A^1(\tfrac12,\tfrac32)/\mathcal N$ for $\Omega^-\to\Xi^0$ in Eq.~\eqref{eq:spinchange_F1A_32to12}.
In the static limit, where $\mathcal N$ cancels the factor $\sqrt{2E_i\,2E_f}$ in Eq.~\eqref{eq:master_integral}, we obtain $\mathcal F_1^{A,\text{stat.}}=-2$ for $\Omega_c^0\to\Omega^-$ and $\mathcal F_1^{A,\text{stat.}}=+2$ for $\Omega^-\to\Xi^0$.

To relate $\mathcal F_1^A$ to $\mathcal C_5^A$ in the Adler basis, we take the zero-recoil limit ($\omega_i=M_i(M_i-M_f)$ and $\omega_f=M_f(M_i-M_f)$ with $M=M_i$) of the basis relations in Eqs.~\eqref{eq:spinchange_F_Adler_map_13_axial} and~\eqref{eq:spinchange_F_Adler_map_31}, which gives
\begin{equation}
\mathcal F_1^A = \mathcal C_5^A + \frac{M_i - M_f}{M_i}
\begin{cases}
\mathcal C_3^A + \dfrac{M_f}{M_i}\mathcal C_4^A, & \Omega_c^0 \to \Omega^-, \\[2pt]
\mathcal C_3^A + \mathcal C_4^A, & \Omega^- \to \Xi^0.
\end{cases}
\label{eq:F1A_C5A_zerorecoil_relation}
\end{equation}
When the baryon mass splitting is neglected in the $\mathrm{SU}(6)$ symmetry limit ($M_i=M_f$), the second term vanishes and gives $\mathcal C_5^{A,\text{stat.}}=\mathcal F_1^{A,\text{stat.}}=\mp 2$, as summarized in Table~\ref{tab:slot_spinchange_sf}.

\section{Momentum transfer dependence of the form factors}
\label{app:form_factor_q2}

\begin{figure*}[t!]
\centering
\includegraphics[width=\textwidth]{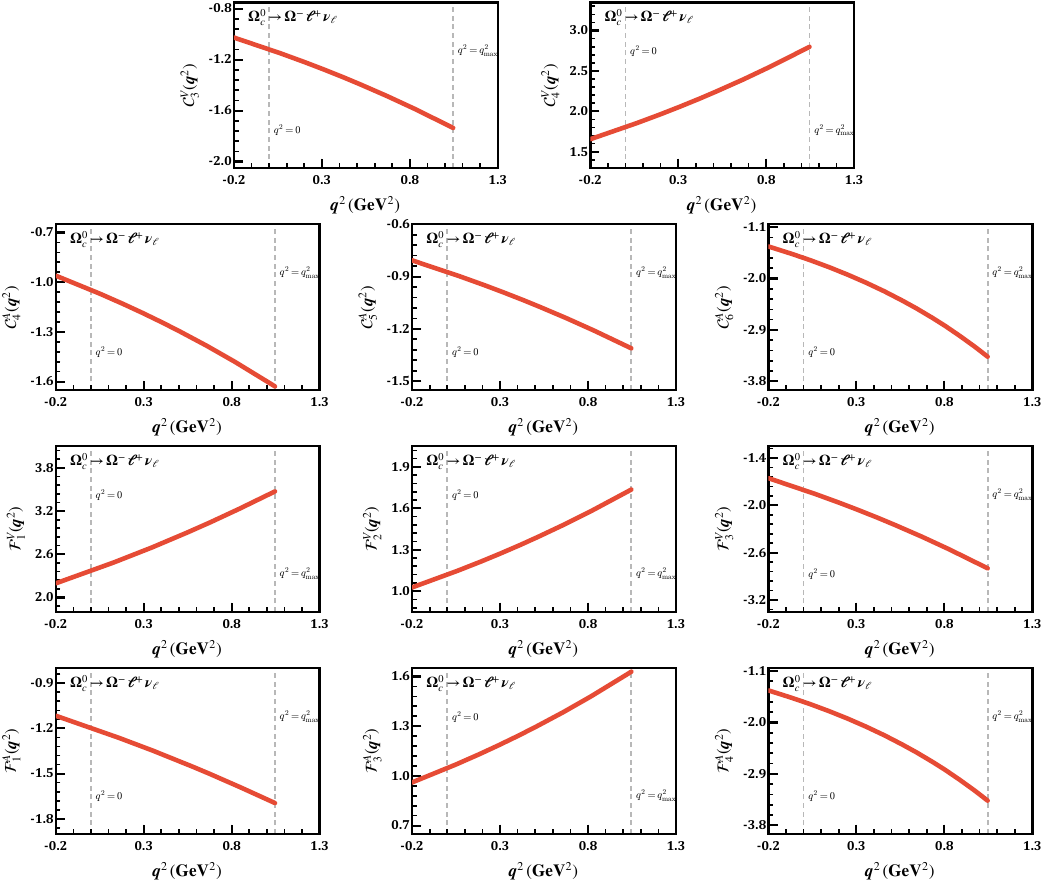}
\caption{
  Form factors for $\Omega_c^0\to\Omega^-\ell^+\nu_\ell$ in the Adler basis
  (upper two rows) and the unreduced $\mathcal F_i$ basis (lower two rows). The vertical
  dashed lines mark $q^2=0$ and $q^2=q^2_{\max}$. The longitudinal relation
  $\mathcal C_6^A=\mathcal F_4^A$ includes the $D_s$ pole prescription.
}
\label{fig:Omegac_to_Omega_form_factors_q2}
\end{figure*}

\begin{figure*}[t!]
\centering
\includegraphics[width=\textwidth]{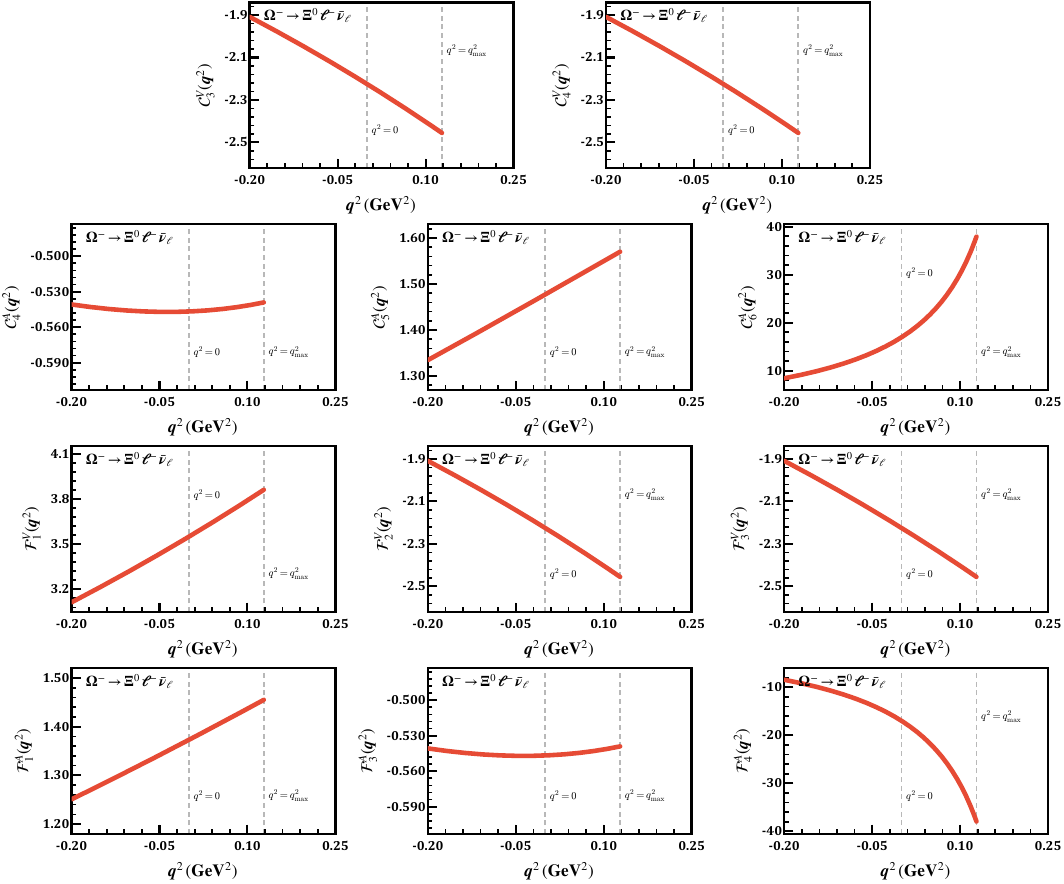}
\caption{
  Form factors for $\Omega^-\to\Xi^0\ell^-\bar{\nu}_\ell$ in the Adler basis
  (upper two rows) and the unreduced $\mathcal F_i$ basis (lower two rows). The
  vertical dashed lines mark $q^2=0$ and $q^2=q^2_{\max}$. The longitudinal
  relation $\mathcal C_6^A=-\mathcal F_4^A$ includes the $K$ pole prescription.
}
\label{fig:Omega_to_Xi0_form_factors_q2}
\end{figure*}

The $q^2$ dependence of the transition form factors for $\Omega_c^0\to\Omega^-$ and $\Omega^-\to\Xi^0$ in both the Adler and unreduced bases is shown in Figs.~\ref{fig:Omegac_to_Omega_form_factors_q2} and~\ref{fig:Omega_to_Xi0_form_factors_q2}, respectively.
The curves cover both the spacelike ($q^2<0$) and timelike ($0\leq q^2\leq q_{\max}^2$) regions, while the components that vanish identically are omitted.

\let\oldbib\thebibliography
\renewcommand{\thebibliography}[1]{\oldbib{#1}\setlength{\itemsep}{-0.5pt}\setlength{\parskip}{0pt}}
\bibliography{ref}

\end{document}